\pdfoutput=1
\documentclass[10pt,twocolumn,a4paper]{article}
\usepackage[a4paper,margin=19mm,columnsep=7mm,footskip=9mm]{geometry}
\usepackage[numbers,sort&compress]{natbib}
\providecommand{\journal}[1]{}
\usepackage[T1]{fontenc}
\usepackage[utf8]{inputenc}
\usepackage{lmodern}
\usepackage{amsmath,amssymb}
\usepackage{graphicx}
\usepackage{booktabs}
\usepackage{longtable}
\usepackage{siunitx}
\usepackage{xcolor}
\usepackage{microtype}
\usepackage{xurl}
\usepackage{adjustbox}
\usepackage{xtab}
\usepackage[switch]{lineno}
\usepackage[colorlinks=true,linkcolor=blue!50!black,citecolor=blue!50!black,urlcolor=blue!50!black]{hyperref}
\hypersetup{pdftitle={Assessing the positional uncertainty of Ptolemy's Hispania: calibrated error ellipses},
  pdfsubject={Journal of Cultural Heritage},pdfauthor={},pdfkeywords={Claudius Ptolemy, Georeferencing, Historical cartography, Conformal prediction, Mahalanobis distance, Cross-validation}}
\graphicspath{{./}}
\renewcommand{\floatpagefraction}{0.75}\renewcommand{\dblfloatpagefraction}{0.75}
\newcommand{\numLooMaeA}{68.1}
\newcommand{\numBlockMaeA}{71.5}

\newcommand{\numBicA}{363.9}
\newcommand{\numCovOneA}{38.8}
\newcommand{\numZonesA}{22}
\newcommand{\numQninetyA}{2.24}
\newcommand{\numCovNinetyA}{90.8}
\newcommand{\numQnfA}{2.68}
\newcommand{\numCovNinetyFiveA}{95.9}
\newcommand{\numCovGaussNinetyFiveA}{93.9}
\newcommand{\numQSixtyEightA}{1.58}
\newcommand{\numCovSixtyEightA}{68.4}
\newcommand{\numLooMaeB}{68.4}
\newcommand{\numBlockMaeB}{78.5}

\newcommand{\numBicB}{385.8}
\newcommand{\numCovOneB}{45.9}

\newcommand{\numLooMaeC}{65.7}
\newcommand{\numBlockMaeC}{86.3}

\newcommand{\numBicC}{399.8}
\newcommand{\numCovOneC}{48.0}

\newcommand{\numAdjRlat}{0.960}
\newcommand{\numAdjRlon}{0.933}
\newcommand{\numLooMedA}{62.3}

\newcommand{\numLrtABp}{0.472}
\newcommand{\numLrtBCp}{0.004}
\newcommand{\numResetLatp}{0.003}
\newcommand{\numResetLatHolm}{0.024}
\newcommand{\numMardiaKp}{0.001}
\newcommand{\numMardiaKHolm}{0.010}
\newcommand{\numHZp}{0.166}
\newcommand{\numNTests}{45}
\newcommand{\numMoranLon}{0.098}
\newcommand{\numMoranLonp}{0.020}

\newcommand{\numMoranLatp}{0.082}
\newcommand{\numLmErrLonp}{0.042}
\newcommand{\numLmErrLatp}{0.244}
\newcommand{\numVgRange}{30}
\newcommand{\numGlsMae}{61.0}
\newcommand{\numGlsWp}{0.003}

\newcommand{\numNInfluential}{11}
\newcommand{\numLooNoInfl}{67.9}

\newcommand{\numAxisA}{63.2}
\newcommand{\numAxisB}{46.9}
\newcommand{\numAxisAlo}{53.9}
\newcommand{\numAxisAhi}{71.7}
\newcommand{\numAxisBlo}{37.4}
\newcommand{\numAxisBhi}{53.4}
\newcommand{\numAzimuth}{79}
\newcommand{\numAzlo}{57}
\newcommand{\numAzhi}{106}

\newcommand{\numBoxMp}{0.353}

\newcommand{\numCovThree}{95.9}
\newcommand{\numCovThreep}{0.024}
\newcommand{\numNBeyondThree}{4}

\newcommand{\numNOutNinetyFive}{3}
\newcommand{\numOutNinetyFive}{Arunda, Tudae, Segovia}
\newcommand{\numGaussK}{2.448}
\newcommand{\numCovNinetyFiveBlocks}{95.9}

\newcommand{\numQnfGlobal}{3.06}
\newcommand{\numQnfLocalMedian}{2.70}
\newcommand{\numCircleRadiusNf}{160}
\newcommand{\numAreaRatioLocal}{1.20}
\newcommand{\numAxisANf}{169}
\newcommand{\numAxisBNf}{126}
\newcommand{\numAxisAGauss}{155}
\newcommand{\numAxisBGauss}{115}
\newcommand{\numCovOneLocal}{39.8}
\newcommand{\numCovOneBlocks}{40.8}
\newcommand{\numNCovOne}{38}
\newcommand{\numCovSixtyEightBlocks}{61.2}
\newcommand{\numCovSixtyEightLo}{58.6}
\newcommand{\numCovSixtyEightHi}{76.7}
\newcommand{\numNCovSixtyEight}{67}

\newcommand{\numGaussSixtyEightK}{1.51}
\newcommand{\numPSixtyEight}{0.29}
\newcommand{\numAreaRatioSixtyEight}{2.5}
\newcommand{\numNOutSixtyEight}{30}

\newcommand{\numNinetyeightLoo}{68.1}

\newcommand{\numNinetyeightBlock}{71.5}

\newcommand{\numNinetyeightKrigSite}{61.0}
\newcommand{\numNinetyeightKrigPred}{70.6}
\newcommand{\numNinetyeightVgRange}{30}

\newcommand{\numExtLoo}{72.0}

\newcommand{\numExtBlock}{77.6}
\newcommand{\numExtCovOne}{48.5}
\newcommand{\numExtCovSixtyEight}{68.5}
\newcommand{\numExtCovNinetyFive}{95.4}
\newcommand{\numExtQSixtyEight}{1.37}
\newcommand{\numExtQnf}{3.05}
\newcommand{\numExtKrigSite}{53.7}
\newcommand{\numExtKrigPred}{62.6}
\newcommand{\numExtVgRange}{64}
\newcommand{\numExtAxisA}{67.8}
\newcommand{\numExtAxisB}{52.5}
\newcommand{\numExtNAdded}{143}
\newcommand{\numExtMaeOrig}{67.0}
\newcommand{\numExtMaeAdded}{75.5}
\newcommand{\numExtMaeCertain}{76.6}
\newcommand{\numExtNCertain}{79}
\newcommand{\numExtMaeProbable}{76.5}
\newcommand{\numExtNProbable}{48}
\newcommand{\numExtMaeUncertain}{66.8}
\newcommand{\numExtNUncertain}{16}

\newcommand{\numIdentPNinetyFive}{0.028}
\newcommand{\numIdentLaminiumPredLat}{39.45}
\newcommand{\numIdentLaminiumPredLonAbs}{3.43}

\newcommand{\numIdentLaminiumAxisASixtyEight}{94}
\newcommand{\numIdentLaminiumAxisBSixtyEight}{66}

\newcommand{\numIdentLaminiumDaimielD}{1.01}
\newcommand{\numIdentLaminiumDaimielP}{0.60}

\newcommand{\numIdentLaminiumArgamasillaDeAlbaD}{1.02}
\newcommand{\numIdentLaminiumArgamasillaDeAlbaP}{0.59}

\newcommand{\numIdentLaminiumAlhambraP}{0.28}

\newcommand{\numIdentLaminiumNCand}{8}
\newcommand{\numIdentLaminiumNInSixtyEight}{4}

\newcommand{\numIdentLaminiumMinP}{0.12}

\newcommand{\numIdentLaminiumBestOverLast}{4.9}
\newcommand{\numIdentLaminiumOmegaShiftKm}{37}

\newcommand{\numIdentLaminiumOmegaBestD}{0.59}
\newcommand{\numIdentLaminiumOmegaBestP}{0.84}
\newcommand{\numIdentLaminiumOmegaNInSixtyEight}{3}

\newcommand{\numIdentIntercatiaNCand}{10}

\newcommand{\numIdentIntercatiaMinP}{0.46}
\newcommand{\numIdentIntercatiaMaxP}{0.88}

\newcommand{\numIdentIntercatiaBestOverLast}{1.9}

\newcommand{\datasetref}[1]{\expandafter\def\csname ds@#1\endcsname{}}
\datasetref{Grasshoff2019}\datasetref{Pleiades2016}\datasetref{Hotham2026}\datasetref{IGN}\datasetref{PiconCode}
\AtBeginDocument{%
  \let\jchorigthebibliography\thebibliography
  \renewcommand{\thebibliography}[1]{\jchorigthebibliography{#1}%
    \let\jchorigbibitem\bibitem
    \renewcommand{\bibitem}[2][]{\jchorigbibitem{##2}\ifcsname ds@##2\endcsname[dataset]\ \fi}}}
\newcommand{\mapnote}{Map lines delineate study areas and do not necessarily depict accepted national boundaries.}
\journal{Journal of Cultural Heritage}

\usepackage{newtxtext}
\usepackage{newtxmath}
\usepackage{caption}
\usepackage{titlesec}
\titleformat{\section}{\normalfont\large\bfseries}{\thesection}{0.6em}{}
\titleformat{\subsection}{\normalfont\normalsize\bfseries}{\thesubsection}{0.6em}{}
\titlespacing*{\section}{0pt}{2.2ex plus 1ex minus .3ex}{1ex plus .3ex}
\titlespacing*{\subsection}{0pt}{1.8ex plus .8ex minus .3ex}{.6ex plus .2ex}
\hypersetup{pdfauthor={Jes\'us M. Romera, Irantzu \'Alvarez, Artzai Pic\'on},
  pdfsubject={Preprint submitted to the Journal of Cultural Heritage}}
\makeatletter
\@for\rc@ds:={Grasshoff2019,Pleiades2016,Hotham2026,IGN,PiconCode}\do{%
  \expandafter\let\csname ds@\rc@ds\endcsname\@undefined}
\makeatother
\newcommand{\aff}[1]{\textsuperscript{#1}}

\begin{document}
\twocolumn[{%
\begin{center}
{\LARGE\bfseries Assessing the positional uncertainty of Ptolemy's Hispania: calibrated error ellipses\par}
\vspace{4mm}
{\large Jes\'us M. Romera\aff{a,$\ast$,$\dagger$}\quad
Irantzu \'Alvarez\aff{b}\quad Artzai Pic\'on\aff{c,d,$\dagger$}\par}
\vspace{2.5mm}
{\footnotesize\itshape
\aff{a}Department of Mechanical Engineering, Bilbao School of Engineering, University of the Basque Country (EHU), Bilbao, Spain\\
\aff{b}Department of Graphic Design and Engineering Projects, Bilbao School of Engineering, University of the Basque Country (EHU), Bilbao, Spain\\
\aff{c}Department of Automatic Control and Systems Engineering, Bilbao School of Engineering, University of the Basque Country (EHU), Bilbao, Spain\\
\aff{d}TECNALIA, Basque Research and Technology Alliance (BRTA), Derio, Spain\par}
\vspace{4mm}
\begin{minipage}{0.92\textwidth}
\small\noindent\rule{\textwidth}{0.4pt}\par\vspace{1.5mm}
\noindent\textbf{Abstract.} Claudius Ptolemy's \emph{Geography} (2nd century AD) gives coordinates for hundreds of places of Roman Hispania and is routinely used to weigh competing proposals for the location of lost towns. That use requires a transformation to modern coordinates and an honest statement of how far off the transformed position may be. We establish both on 98 towns selected by a conservative criterion: broad academic consensus on their identification and support from at least one of three lines of evidence (agreement with distances in Roman itineraries, Roman epigraphy naming the town found at the site or in its \emph{ager}, or toponymic continuity documented in medieval sources). Polynomial transformations of order 1--3 are compared under leave-one-out and spatial-block validation, and the regression assumptions of the linear one are tested. The linear transformation is the most robust (mean error \numLooMaeA{} km in leave-one-out and \numBlockMaeA{} km in spatial blocks, against \numBlockMaeC{} km for order 3). Its error ellipse (semi-axes \numAxisA{} $\times$ \numAxisB{} km, major axis \numAzimuth\textdegree{} from north) has a Gaussian core: the 1$\sigma$ ellipse contains \numCovOneA\% of the held-out towns against 39.3\% expected. Because the errors have heavier tails than a Gaussian, an inner 68\% and an outer 95\% region are calibrated conformally (radii \numQSixtyEightA$\sigma$ and \numQnfA$\sigma$); they contain \numCovSixtyEightA\% and \numCovNinetyFiveA\% of the held-out towns, and \numCovSixtyEightBlocks\% and \numCovNinetyFiveBlocks\% under spatial blocks. Mapped over Ptolemy's graticule, the two regions are quantitative identification evidence. For Laminium, Daimiel and Argamasilla de Alba fit best ($P=\numIdentLaminiumDaimielP$ and \numIdentLaminiumArgamasillaDeAlbaP) and \numIdentLaminiumNInSixtyEight{} of \numIdentLaminiumNCand{} proposed sites lie inside the 68\% region; for Intercatia, whose coordinates agree in every reading, all \numIdentIntercatiaNCand{} proposed sites lie inside it, so geography alone cannot choose among them. On 241 places with less certain identifications the method keeps its 95\% coverage but its errors grow, which supports the conservative selection. An open browser calculator returns both regions for any coordinate pair.\par\vspace{1.5mm}
\par\vspace{1mm}
\noindent\rule{\textwidth}{0.4pt}
\end{minipage}
\end{center}
\vspace{5mm}}]
{\renewcommand{\thefootnote}{}\footnotetext{$^{\ast}$Corresponding author. E-mail: \href{mailto:jesusmaria.romera@ehu.eus}{jesusmaria.romera@ehu.eus}\\
$^{\dagger}$These authors contributed equally to this work.\\
\emph{Preprint. Submitted to the Journal of Cultural Heritage.}}}

%======================================================================
\section{Introduction}\label{sec:intro}
Ptolemy's \emph{Geography} is the only ancient source that gives coordinates for a large set of places of the Roman world. Book II, chapters 4--6, lists the towns, river mouths and capes of Baetica, Lusitania and Tarraconensis with longitudes counted from the Blessed Isles and latitudes from the equator \cite{Berggren2000,Stueckelberger2006}. For places whose name has not survived and whose remains are not conclusive, these coordinates are often the only quantitative clue, and they are used to weigh competing proposals for a site \cite{Romera2020,Romera2025}. Read literally, however, they place Hispania more than a thousand kilometres east of its real position, stretched and tilted, so any use of them needs a correction, and the correction is only useful if it says how far off it is likely to be.

The errors combine a global scale error in longitude tied to Ptolemy's small Earth \cite{Russo2013,Tupikova2013}, local shifts of groups of places, rounding to fractions of a degree \cite{Marx2011,Isaksen2011} and copying errors in the manuscript transmission \cite{Marx2011,Defaux2017}. The geodetic--statistical programme of Kleineberg, Marx, Knobloch and Lelgemann fits scale-and-shift transformations to identified places, groups them into units of homogeneous distortion and flags gross errors \cite{Kleineberg2010,Marx2012}; it was applied to Hispania \cite{Kleineberg2012}. Tsorlini analysed about 520 Iberian coordinate pairs with transformations up to second order \cite{Tsorlini2009}, Defaux reconstructed the sources of the Iberian catalogue \cite{Defaux2017}, and Hotham compared global and regional fits over the whole \emph{Geography} \cite{Hotham2026}. The open catalogue of Gra{\ss}hoff and co-workers gives both recensions in machine-readable form \cite{Grasshoff2019}. Fitting a transformation and visualising the residual distortion is standard in the study of historical maps \cite{Tobler1966,Jenny2011}, and matching historical maps to modern surveys still serves to reconstruct lost settlements \cite{Tanikawa2026}; those tools describe how distorted a map is, whereas the question here is predictive: where is a place that is not among the control points, and how sure can we be?

For Hispania, Romera and P\'erez-Acebo \cite{Romera2020} proposed separate linear regressions of modern longitude and latitude on Ptolemy's values over 48 well-identified towns, and read the scatter of the residuals as a bivariate normal confidence region; here the control set is extended to 98 towns. Romera et al.\ \cite{Romera2025} used the standard (1$\sigma$) ellipse of that region, together with itineraries, Roman urban remains and descriptions of the landscape, to weigh proposals for lost towns such as Caracca and Laminium: whether a candidate falls inside the ellipse, and the probability of a site lying farther out than the candidate, compare the candidates. The approach is simple and transparent, but its premises have not been examined: whether a linear transformation suffices, whether the residuals behave as the bivariate normal model assumes, and whether the ellipse has the coverage it claims for a town that was not used to build it. Conformal prediction gives regions with finite-sample coverage under exchangeability whatever the error law \cite{Vovk2005,Lei2018,Angelopoulos2023}, which is what a high-probability region needs when the tails are uncertain.

This paper provides that predictive check for Hispania. Its contributions are: (i) a comparison of polynomial transformations of order 1--3 under leave-one-out and spatial-block validation; (ii) a test of the regression assumptions of the linear transformation, including spatial dependence; (iii) conformal 68\% and 95\% regions with their observed out-of-sample coverage, mapped by zones over Ptolemy's graticule, with the 1$\sigma$ ellipse as a check of the Gaussian core; (iv) the use of these regions as identification evidence, with two worked examples; and (v) an evaluation on 241 places with less certain identifications, released with open code and a browser calculator.

%======================================================================
\section{Research aim}\label{sec:aim}
Archaeologists and historians use the longitudes and latitudes of Ptolemy's \emph{Geography} to argue where a lost Roman town lay; such arguments are only as good as the stated uncertainty of the coordinates once translated to a modern map. The aim of this study is to establish that uncertainty for Roman Hispania on a statistically defensible basis, and to show how it can be used as evidence. Using 98 towns whose modern location is securely known, we ask how complex the transformation must be, whether the assumptions behind the usual confidence ellipse hold, and whether an ellipse that claims a given probability of containing the true site keeps that promise for towns that were not used to build it. The answer is a pair of validated regions, 68\% and 95\%, mapped zone by zone over the peninsula, and a probability score that can be attached to any proposed site.

%======================================================================
\section{Materials and methods}\label{sec:materials}

\subsection{Control towns}
Because the identification of Ptolemaic toponyms is one of the main sources of uncertainty in historical-geographical work, the control set was selected conservatively from the settlements of \emph{Geography} II.4--6. A town was admitted only if there is broad academic consensus on its modern location and if it is supported by at least one of three categories of evidence: (i) agreement with the distances recorded in Roman itineraries, the proposed location being consistent with the spatial relationships of the ancient route records; (ii) direct Roman epigraphic evidence, that is, inscriptions explicitly naming the settlement found at the site or within its \emph{ager}; or (iii) toponymic continuity documented through medieval sources, which trace the ancient name to its modern form. Towns without such support, or subject to substantial scholarly disagreement, were excluded: the rule favours the reliability of the identification over sample size and keeps out uncertainties unrelated to Ptolemy's coordinates. The 98 towns retained are about 22\% of the c.\ 450 settlements that Ptolemy lists for Hispania: 22 in Baetica, 15 in Lusitania and 61 in Tarraconensis (Fig.~\ref{fig:s-data} and Table~\ref{tab:s-places} of the supplementary material).

\begin{figure*}[!t]
\centering
\includegraphics[width=\textwidth]{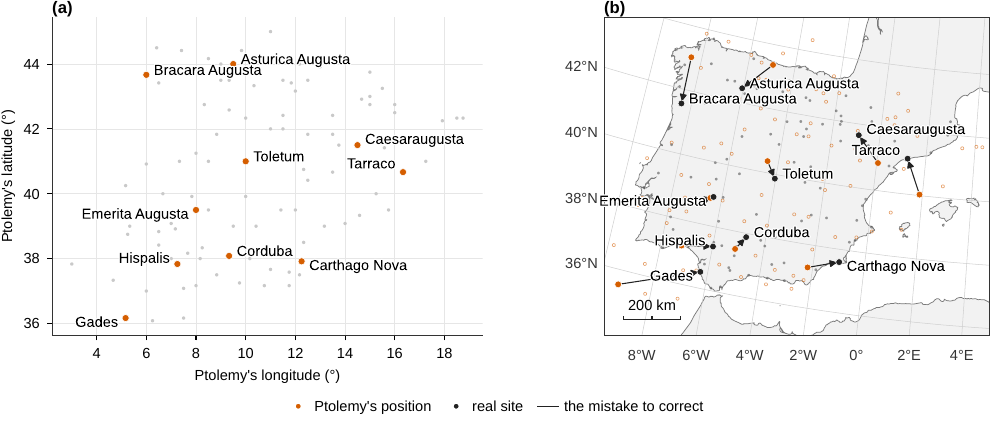}
\caption{The problem. (a) Ptolemy's coordinates of the 98 control towns in his own frame (grey), with ten well-known towns highlighted. (b) The same coordinates on a modern map after a shift by the mean offset only; arrows run from the shifted Ptolemaic position to the real site. \mapnote}\label{fig:problem}
\end{figure*}

Ptolemaic coordinates were taken from M\"uller's edition (Paris, 1883) \cite{Muller1883}. Modern coordinates (WGS84) of both the Spanish and the Portuguese towns were read from Google Maps; as a check, they agree with the Pleiades gazetteer \cite{Pleiades2016} with a median difference of \SI{0.9}{\km}. Read literally, Ptolemy's coordinates are on average \SI{1224}{\km} from the real sites; a shift by the mean offset still leaves \SI{121}{\km} under leave-one-out validation, and the remaining error has a clear structure of scale and rotation (Fig.~\ref{fig:problem}).

\subsection{Transformations and validation}
The transformations are fitted in degrees on centred Ptolemaic coordinates, $x=\lambda_P-10$ and $y=\varphi_P-40$. Modern latitude and longitude are each modelled as a polynomial of total order $d\in\{1,2,3\}$ in $(x,y)$, with $p=3$, 6 and 10 coefficients per equation, fitted by ordinary least squares (OLS). Order 1 is the affine map of \cite{Romera2020} with a joint error covariance; orders 2 and 3 allow the curvature attributed to projection and regional distortions \cite{Tsorlini2009}. In-sample fit is summarised by AIC \cite{Akaike1974} and BIC \cite{Schwarz1978} of the joint bivariate Gaussian model and by nested likelihood-ratio tests. Residual vectors are expressed in kilometres east and north of the real site ($e=\Delta\lambda\,111.32\cos\varphi$, $n=\Delta\varphi\,110.57$), and errors are great-circle distances.

Out-of-sample error is measured on the same 98 towns by leave-one-out (LOO) validation, in which every town is predicted by a map fitted on the other 97, by 10-fold cross-validation repeated 20 times, and by spatial-block validation, in which the towns are grouped into 10 contiguous blocks by $k$-means and each block is predicted from the others \cite{Roberts2017}. Spatial blocks mimic a town in an area with few known neighbours and penalise maps that interpolate local noise. Paired differences are tested with the Wilcoxon signed-rank test \cite{Wilcoxon1945} with Holm's correction \cite{Holm1979}.

\subsection{Regression assumptions and spatial structure}
The assumptions of the selected transformation are tested for each equation: linearity (rainbow \cite{Utts1982}, Harvey--Collier \cite{HarveyCollier1977}, RESET \cite{Ramsey1969}); univariate normality (Shapiro--Wilk \cite{ShapiroWilk1965}, Jarque--Bera \cite{JarqueBera1987}) and bivariate normality (Mardia \cite{Mardia1970}, Henze--Zirkler \cite{HenzeZirkler1990}); homoscedasticity (Breusch--Pagan \cite{BreuschPagan1979}, White \cite{White1980}, Goldfeld--Quandt \cite{GoldfeldQuandt1965}); and independence (Ljung--Box \cite{LjungBox1978}, runs and Durbin--Watson \cite{DurbinWatson1950} in three orderings), with Holm's correction over the battery. Spatial independence is assessed with Moran's $I$ \cite{Moran1950}, local Moran's $I$ \cite{Anselin1995} with false-discovery-rate control \cite{BenjaminiHochberg1995}, Lagrange-multiplier tests \cite{Anselin1996} and the semivariogram of the residual vectors \cite{Cressie1993}. Influence and robustness are examined with Cook's distance \cite{Cook1977}, M-estimators \cite{Huber1964}, HC3 \cite{MacKinnonWhite1985}, bootstrap \cite{EfronTibshirani1993} and jackknife \cite{Efron1981} standard errors (statsmodels \cite{Seabold2010}, PySAL \cite{Rey2007}).

\subsection{The error ellipse and its Gaussian core}
Let $\mathbf r=(e,n)$ be the residual vector of a town and $\Sigma$ the covariance of the residual vectors. The $c\sigma$ ellipse around a predicted position is $\{\mathbf r:\mathbf r^\top\Sigma^{-1}\mathbf r\le c^2\}$, and $d=\sqrt{\mathbf r^\top\Sigma^{-1}\mathbf r}$ is the Mahalanobis distance of a site. Under bivariate normality $d^2\sim\chi^2_2$, so the ellipse contains the true site with probability $1-e^{-c^2/2}$. As in \cite{Romera2025}, the standard ellipse, $c=1$, has probability 39.3\%. Here it is a check that the core of the residuals is Gaussian, which justifies the score $P$ below; it is not used as a region. Its coverage is checked out of sample: for every held-out town, $\Sigma=\mathbf R^\top\mathbf R/(m-p)$ is estimated from the residuals $\mathbf R$ of the $m=97$ training towns only, and the town counts as covered if $d\le1$. Besides this global $\Sigma$, a zone $\Sigma$ is computed from the 25 training towns whose predictions are nearest, shrunk towards the global one with a weight of 10 towns; provincial and leverage-inflated variants are given in the supplementary material. Coverage is reported with Wilson intervals \cite{Wilson1927}, and the semi-axes and orientation of the full-fit ellipse with pairs-bootstrap 95\% intervals.

\subsection{The 68\% and 95\% conformal regions}
A Gaussian ellipse at level $\alpha$, $c=\sqrt{\chi^2_{2,\alpha}}$ (\numGaussSixtyEightK{} at 68\%, \numGaussK{} at 95\%), relies on the shape of the bivariate normal beyond its core. Both regions are therefore calibrated conformally \cite{Vovk2005,Lei2018,Angelopoulos2023}: the score of a town is its Mahalanobis distance under the zone $\Sigma$ of its neighbours, and the radius $q_\alpha$ is the $\lceil \alpha(m+1)\rceil$-th smallest of the $m$ calibration scores, which guarantees at least $\alpha$ coverage under exchangeability whatever the error law. The 68\% (inner) and 95\% (outer) regions are the zone's 1$\sigma$ ellipse scaled by $q_{68}$ and $q_{95}$. Their out-of-sample coverage is obtained by nesting: for each held-out town, the calibration scores come from a leave-one-out loop inside the training towns, so the held-out town never enters its own $\Sigma$ or radius \cite{Barber2021}. The same is done under spatial blocks and over levels 0.50--0.99 for a calibration curve; the Gaussian 95\% ellipse, a conformal region with global $\Sigma$ and a conformal circle are evaluated for comparison.

% 5p layout: wide floats declared one page ahead of their first mention (two-column figure* floats go to the next page top).
\begin{table*}[!t]
\centering
\caption{Polynomial order of the map (98 cities). $p$: coefficients of both equations; AIC/BIC: joint bivariate Gaussian likelihood; MAE: mean great-circle error (km) under leave-one-out (LOO), 10-fold cross-validation repeated 20 times and 10 spatial blocks; P90: 90th percentile of the LOO error. Nested likelihood-ratio tests: 1 vs 2: $\chi^2_{6}=5.6$, $p=0.472$; 2 vs 3: $\chi^2_{8}=22.6$, $p=0.004$; 1 vs 3: $\chi^2_{14}=28.2$, $p=0.013$.}
\label{tab:orders}
\begin{adjustbox}{max width=\linewidth}
\begin{tabular}{rrrrrrrrrr}
\toprule
Order & $p$ & adj.\ $R^2$ lat & adj.\ $R^2$ lon & AIC & BIC & LOO MAE & 10-fold MAE & Block MAE & LOO P90 \\
\midrule
1 & 6 & 0.9596 & 0.9335 & 340.6 & 363.9 & 68.1 & 68.2 & 71.5 & 124 \\
2 & 12 & 0.9584 & 0.9350 & 347.0 & 385.8 & 68.4 & 68.5 & 78.5 & 125 \\
3 & 20 & 0.9636 & 0.9363 & 340.4 & 399.8 & 65.7 & 66.2 & 86.3 & 143 \\
\bottomrule
\end{tabular}\end{adjustbox}
\end{table*}

\begin{figure*}[!t]
\centering
\includegraphics[width=\textwidth]{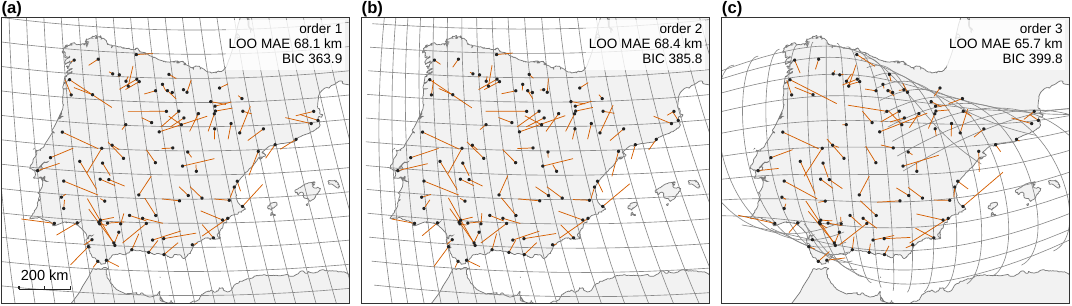}
\caption{Transformations of order 1 (a), 2 (b) and 3 (c): Ptolemy's graticule (every degree) mapped to the modern frame, and leave-one-out errors (lines from the predicted to the real position of each town). Insets: LOO mean error and joint BIC. The transformations act on degrees and order 1 is linear in degrees; its graticule looks slightly curved only because the maps are drawn in the ETRS89-LAEA projection (EPSG:3035). \mapnote}\label{fig:orders}
\end{figure*}

\subsection{Zones on Ptolemy's graticule}
A region attached to every town would clutter the map and hide the regularity of the error. We use as zones every second node of Ptolemy's graticule (meridians 2\textdegree--20\textdegree{} and parallels 35\textdegree--45\textdegree{} of Ptolemy) mapped to modern coordinates, keeping only nodes on land and inside the convex hull of the 98 towns buffered by 25 km, so that nothing is extrapolated. Each zone carries the zone $\Sigma$ of its 25 nearest towns and its 68\% and 95\% regions.

\subsection{The regions as identification evidence}
For a Ptolemaic entry and a candidate modern site, the Mahalanobis distance $d$ of the site from the predicted position, under the $\Sigma$ of the zone, measures how well the site agrees with Ptolemy's coordinates. $P=\exp(-d^2/2)$ is the Gaussian probability that a true site would lie farther from the prediction than the candidate (the $P_{\mathrm{out}}$ of \cite{Romera2025}): 1 at the prediction, \numPSixtyEight{} on the boundary of the 68\% region, \numIdentPNinetyFive{} on that of the 95\% region and 0.011 at 3$\sigma$; the Gaussian core checked by the 1$\sigma$ ellipse is what makes this reading valid. A candidate inside the 68\% region ($d\le q_{68}$) agrees with the coordinates as well as the better two thirds of true sites; being outside it is not an exclusion. A candidate outside the 95\% region would need an explanation, such as a copying error, since only about one true site in twenty lies there. Two candidates for the same entry are compared by the ratio of their $P$ values. As in \cite{Romera2025}, this geographic criterion is one of several, with the itineraries, the Roman urban remains and the descriptions of the landscape, and it never decides alone.

\subsection{Software and calculator}
All analyses are stages of an open, versioned pipeline (DVC, Python) that writes every number, table and figure of this paper \cite{PiconCode}. A static browser calculator \cite{PiconCalc} applies the same fitted transformation and regions to any coordinate pair and, in reverse, ranks the Ptolemaic entries that a modern site could be.

%======================================================================
\begin{table*}[!t]
\centering
\caption{Coverage of the regions of the order-1 map on the 98 cities: percentage of held-out cities whose real site falls inside the region of their own prediction (Wilson 95\,\% interval). Radius in $\sigma$ units (Mahalanobis) or km. Expected: 39.3\,\% for the 1$\sigma$ ellipse of a bivariate normal error, at least the nominal level for a conformal region. LOO: leave-one-out; blocks: 10 spatial blocks held out in turn. The regions used in the paper and in the calculator are in bold; the 1$\sigma$ ellipse and the Gaussian 95\,\% ellipse are shown for comparison.}
\label{tab:coverage}
\begin{adjustbox}{max width=\linewidth}
\begin{tabular}{lrrrr}
\toprule
Region & Radius & Expected (\%) & LOO (\%) & Blocks (\%) \\
\midrule
1$\sigma$ ellipse, global $\Sigma$ (normality check) & 1 & 39.3 & 38.8 [29.7, 48.7] & 40.8 \\
\textbf{68\,\% conformal region, zone $\Sigma$} & 1.58 & $\geq$68.0 & 68.4 [58.6, 76.7] & 61.2 \\
\textbf{95\,\% conformal region, zone $\Sigma$} & 2.68 & $\geq$95.0 & 95.9 [90.0, 98.4] & 95.9 \\
95\,\% conformal region, global $\Sigma$ & 3.06 & $\geq$95.0 & 95.9 [90.0, 98.4] & 95.9 \\
95\,\% Gaussian ellipse ($\chi^2_2$) & 2.45 & 95.0 & 93.9 [87.3, 97.2] & 93.9 \\
95\,\% conformal circle & 160 km & $\geq$95.0 & 95.9 [90.0, 98.4] & 93.9 \\
3$\sigma$ ellipse, global $\Sigma$ (tail check) & 3 & 98.9 & 95.9 [90.0, 98.4] & -- \\
\bottomrule
\end{tabular}\end{adjustbox}
\end{table*}

\begin{figure*}[!t]
\centering
\includegraphics[width=\textwidth]{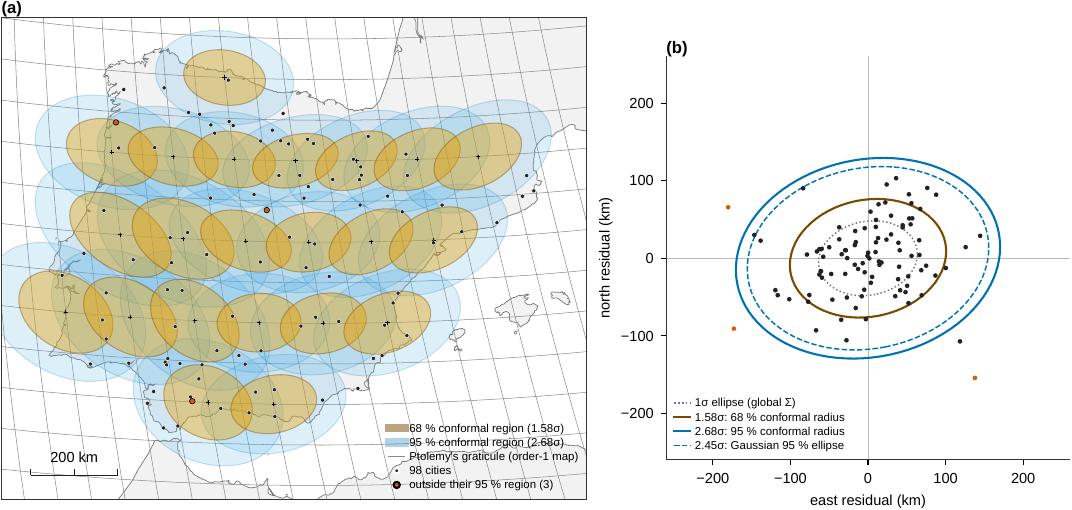}
\caption{The main result. (a) Conformal 68\% (ochre) and 95\% (blue) regions of the order-1 map at every second node of Ptolemy's graticule inside the area of the 98 towns (crosses), with Ptolemy's graticule (grey) and the towns (dots; red: outside their 95\% region). (b) Leave-one-out residual vectors of the 98 towns with the global 1$\sigma$ ellipse (dotted; normality check), the conformal 68\% and 95\% radii and, dashed, the Gaussian 95\% ellipse. \mapnote}\label{fig:zones}
\end{figure*}

\section{Results}\label{sec:results}

\subsection{Order of the transformation}
The order-1 map explains most of the variance (adjusted $R^2$ \numAdjRlat{} for latitude and \numAdjRlon{} for longitude; Table~\ref{tab:orders}); its coefficients express a scale of about 0.84 in longitude and 0.81 in latitude and a rotation of the Ptolemaic frame. Order 2 does not improve the fit (joint likelihood-ratio $p=\numLrtABp$) and order 3 improves it only in latitude (order 2 vs 3, $p=\numLrtBCp$); BIC prefers order 1 (\numBicA{}, against \numBicB{} and \numBicC). Out of sample the picture depends on the validation scheme. Under LOO the three orders are close (\numLooMaeA, \numLooMaeB{} and \numLooMaeC{} km; no Holm-adjusted difference), but under spatial blocks the error grows with the order (\numBlockMaeA, \numBlockMaeB{} and \numBlockMaeC{} km), and the same holds with 15 and 20 blocks. Fig.~\ref{fig:orders} shows why: higher orders bend Ptolemy's graticule strongly near the edges of the control set, where a town in a sparsely sampled area is predicted by extrapolation. The order-1 map is retained; its median LOO error is \numLooMedA{} km.

\subsection{Assumptions and spatial structure}
No linearity, homoscedasticity or independence test rejects after Holm's correction except RESET with a cubic term in latitude (Holm $p=\numResetLatHolm$), a mild curvature that does not translate into better spatial-block predictions (Table~\ref{tab:s-tests}, Fig.~\ref{fig:s-diag}). The marginal residuals are compatible with normality, and so is the joint distribution according to Henze--Zirkler ($p=\numHZp$); Mardia's kurtosis, however, rejects (Holm $p=\numMardiaKHolm$): the bivariate residuals have heavier tails than a Gaussian. Eleven towns exceed Cook's distance $4/n$, but removing them from the training sets changes the LOO error by less than 0.2 km. Moran's $I$ of the longitude residual is small but significant ($I=\numMoranLon$, $p=\numMoranLonp$), that of latitude is not ($p=\numMoranLatp$), and no local cluster survives false-discovery-rate control. The semivariogram reaches its sill within an exponential range of about \numVgRange{} km (Fig.~\ref{fig:s-spatial}): neighbouring towns tend to share part of their error, as expected if Ptolemy derived nearby positions from a common reference.

\subsection{The error ellipse and the 68\% and 95\% regions}
The 1$\sigma$ ellipse of the order-1 map has semi-axes of \numAxisA{} km [\numAxisAlo, \numAxisAhi] and \numAxisB{} km [\numAxisBlo, \numAxisBhi] and its major axis \numAzimuth\textdegree{} from north [\numAzlo, \numAzhi]: Ptolemy's positions are less precise east--west than north--south, as expected from the weaker ancient control of longitude. Box's $M$ does not distinguish the three provinces ($p=\numBoxMp$), so one covariance serves the whole peninsula. Out of sample the core of the errors is Gaussian: \numCovOneA\% of the held-out towns (\numNCovOne{} of 98) fall inside the 1$\sigma$ ellipse, against 39.3\% expected; with the zone $\Sigma$ the figure is \numCovOneLocal\% and under spatial blocks \numCovOneBlocks\% (Table~\ref{tab:coverage}). The conformal 68\% region, with a radius of \numQSixtyEightA$\sigma$ (Gaussian: \numGaussSixtyEightK$\sigma$) and about \numAreaRatioSixtyEight{} times the area of the 1$\sigma$ ellipse, covers \numCovSixtyEightA\% [\numCovSixtyEightLo, \numCovSixtyEightHi] of the towns (\numNCovSixtyEight{} of 98) under nested LOO, but only \numCovSixtyEightBlocks\% under spatial blocks.

\begin{figure}[!tbp]
\centering
\includegraphics[width=\columnwidth]{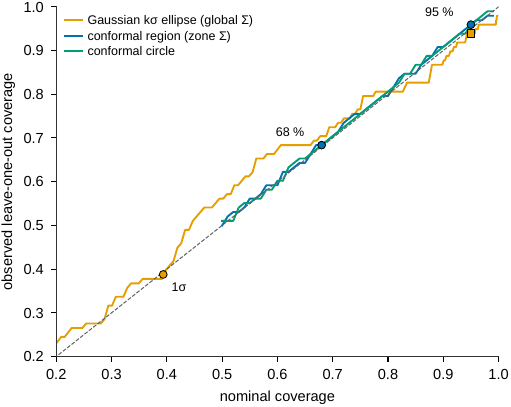}
\caption{Calibration of the regions of the order-1 map under nested leave-one-out validation: observed against nominal coverage of the Gaussian $c\sigma$ ellipse (global $\Sigma$), of the conformal region (zone $\Sigma$) and of a conformal circle. Points: the conformal 68\% and 95\% regions (circles), the 1$\sigma$ ellipse (normality check) and the Gaussian 95\% ellipse (square).}\label{fig:calibration}
\end{figure}

The heavy tails appear only far out. The 3$\sigma$ ellipse contains \numCovThree\% of the towns instead of 98.9\%, and the Gaussian 95\% ellipse (\numGaussK$\sigma$) only \numCovGaussNinetyFiveA\%. The conformal 95\% region, with a radius of \numQnfA$\sigma$ under the zone $\Sigma$, covers \numCovNinetyFiveA\% under nested LOO and \numCovNinetyFiveBlocks\% under spatial blocks; with a global $\Sigma$ it needs \numQnfGlobal$\sigma$, and a circle needs \numCircleRadiusNf{} km. The calibration curve follows the diagonal at every level for the conformal region, whereas the Gaussian ellipse drifts below it at high levels (Fig.~\ref{fig:calibration}). Fig.~\ref{fig:zones} maps both regions over the \numZonesA{} zones of Ptolemy's graticule within the control set. The regions are elongated east--west everywhere, largest in the west and south-west and smallest in the north-west and the centre, and their major axis turns from WNW--ESE in the west to ENE--WSW in the east. \numNOutSixtyEight{} towns fall outside their 68\% region and \numNOutNinetyFive{} outside their 95\% region: \numOutNinetyFive. With order 2 or 3 the zones change little, but their 1$\sigma$ ellipses over-cover in LOO (\numCovOneB\% and \numCovOneC\%; Table~\ref{tab:s-ellipse-orders}), a further sign that the extra terms fit noise.

\subsection{The regions as identification evidence: Laminium and Intercatia}
\begin{figure*}[!t]
\centering
\includegraphics[width=\textwidth]{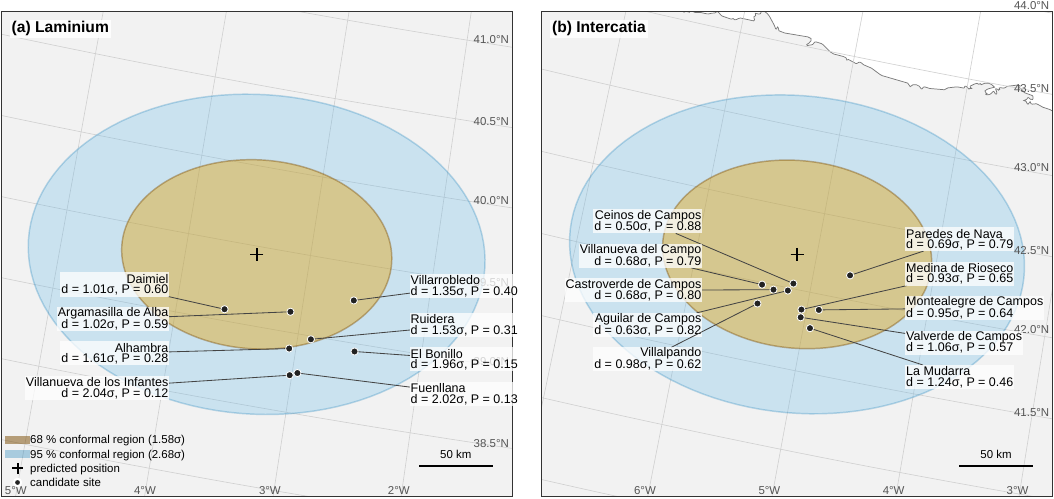}
\caption{Worked examples with M\"uller's readings: (a) Laminium and (b) Intercatia. Predicted position of the order-1 map (cross), its zone conformal 68\% (ochre) and 95\% (blue) regions, and the proposed sites with their Mahalanobis distance $d$ and $P=\exp(-d^2/2)$. Sources of the coordinates in Table~\ref{tab:s-identification}. \mapnote}\label{fig:identification}
\end{figure*}

Ptolemy lists Laminium among the Carpetani and Intercatia among the Vaccaei; the sites of both are disputed \cite{Romera2020,Romera2025,GarciaAlonso2003}. Neither is a control town. For Laminium M\"uller's reading equals that of the $\Xi$ recension (10\textdegree50$'$ E, 39\textdegree55$'$ N); the order-1 map places it at \numIdentLaminiumPredLat\textdegree{} N, \numIdentLaminiumPredLonAbs\textdegree{} W, in a zone whose 68\% region has semi-axes of \numIdentLaminiumAxisASixtyEight{} $\times$ \numIdentLaminiumAxisBSixtyEight{} km (Fig.~\ref{fig:identification}a). Of the \numIdentLaminiumNCand{} proposed sites \cite{Romera2025,GarciaAlonso2003}, Daimiel ($d=\numIdentLaminiumDaimielD$, $P=\numIdentLaminiumDaimielP$) and Argamasilla de Alba ($d=\numIdentLaminiumArgamasillaDeAlbaD$, $P=\numIdentLaminiumArgamasillaDeAlbaP$) fit best and are practically tied; Villarrobledo and Ruidera are also inside the 68\% region, and Alhambra, El Bonillo, Fuenllana and Villanueva de los Infantes lie between the 68\% and 95\% boundaries ($P=\numIdentLaminiumMinP$--\numIdentLaminiumAlhambraP; Table~\ref{tab:identification}). None is excluded, but the best has \numIdentLaminiumBestOverLast{} times the $P$ of the worst. The $\Omega$ recension \cite{Grasshoff2019} reads 10\textdegree20$'$ E, 39\textdegree45$'$ N, which moves the prediction \numIdentLaminiumOmegaShiftKm{} km; Daimiel stays first ($d=\numIdentLaminiumOmegaBestD$, $P=\numIdentLaminiumOmegaBestP$) and \numIdentLaminiumOmegaNInSixtyEight{} candidates remain inside the 68\% region (Table~\ref{tab:s-identification}).

Intercatia is the contrast. Its coordinates (10\textdegree15$'$ E, 43\textdegree25$'$ N) are the same in M\"uller's edition and in both recensions, so the reading is robust, but all \numIdentIntercatiaNCand{} proposed sites \cite{Romera2020,GarciaAlonso2003} lie inside the 68\% region ($d=0.50$--1.24, $P=\numIdentIntercatiaMinP$--\numIdentIntercatiaMaxP; Fig.~\ref{fig:identification}b), and the best, Ceinos de Campos, has only \numIdentIntercatiaBestOverLast{} times the $P$ of the worst. A robust reading is not a discriminating one: these candidates must be weighed by the other criteria. Romera and P\'erez-Acebo \cite{Romera2020} found only Paredes de Nava inside their standard ellipse, fitted with separate regressions on 48 towns; the 98-town map gives a larger region, calibrated out of sample, which contains all ten candidates.

% Generated by src/paper/identification.py from data/identification_candidates.csv.
\begin{table}[!tbp]
\centering
\caption{Geographic fit of the candidate sites of Laminium and Intercatia (M\"uller's readings) to the order-1 prediction of the 98 towns. Distance: km to the predicted position; $d$: Mahalanobis distance under the zone $\Sigma$; $P=\exp(-d^2/2)$: probability that a Gaussian error falls farther than the candidate. 68\,\% and 95\,\%: inside the conformal regions (1.58$\sigma$ and 2.68$\sigma$). Coordinates and sources of the candidates, and the other readings of the entries, in Table~S11.}
\label{tab:identification}
\small
\begin{adjustbox}{max width=\linewidth}
\begin{tabular}{lrrrcc}
\toprule
Candidate & Distance (km) & $d$ ($\sigma$) & $P$ & 68\,\% & 95\,\% \\
\midrule
\multicolumn{6}{l}{\textit{Laminium} (10$^\circ$50$'$ E, 39$^\circ$55$'$ N; predicted 39.45\textdegree{} N, 3.43\textdegree{} W)} \\
\quad Daimiel & 45 & 1.01 & 0.60 & yes & yes \\
\quad Argamasilla de Alba & 46 & 1.02 & 0.59 & yes & yes \\
\quad Villarrobledo & 74 & 1.35 & 0.40 & yes & yes \\
\quad Ruidera & 70 & 1.53 & 0.31 & yes & yes \\
\quad Alhambra & 69 & 1.61 & 0.28 & no & yes \\
\quad El Bonillo & 95 & 1.96 & 0.15 & no & yes \\
\quad Fuenllana & 87 & 2.02 & 0.13 & no & yes \\
\quad Villanueva de los Infantes & 87 & 2.04 & 0.12 & no & yes \\
\multicolumn{6}{l}{\textit{Intercatia} (10$^\circ$15$'$ E, 43$^\circ$25$'$ N; predicted 42.22\textdegree{} N, 5.16\textdegree{} W)} \\
\quad Ceinos de Campos & 20 & 0.50 & 0.88 & yes & yes \\
\quad Aguilar de Campos & 26 & 0.63 & 0.82 & yes & yes \\
\quad Castroverde de Campos & 30 & 0.68 & 0.80 & yes & yes \\
\quad Villanueva del Campo & 32 & 0.68 & 0.79 & yes & yes \\
\quad Paredes de Nava & 39 & 0.69 & 0.79 & yes & yes \\
\quad Medina de Rioseco & 38 & 0.93 & 0.65 & yes & yes \\
\quad Montealegre de Campos & 41 & 0.95 & 0.64 & yes & yes \\
\quad Villalpando & 44 & 0.98 & 0.62 & yes & yes \\
\quad Valverde de Campos & 43 & 1.06 & 0.57 & yes & yes \\
\quad La Mudarra & 52 & 1.24 & 0.46 & yes & yes \\
\bottomrule
\end{tabular}
\end{adjustbox}
\end{table}

\begin{figure*}[!t]
\centering
\includegraphics[width=0.85\textwidth]{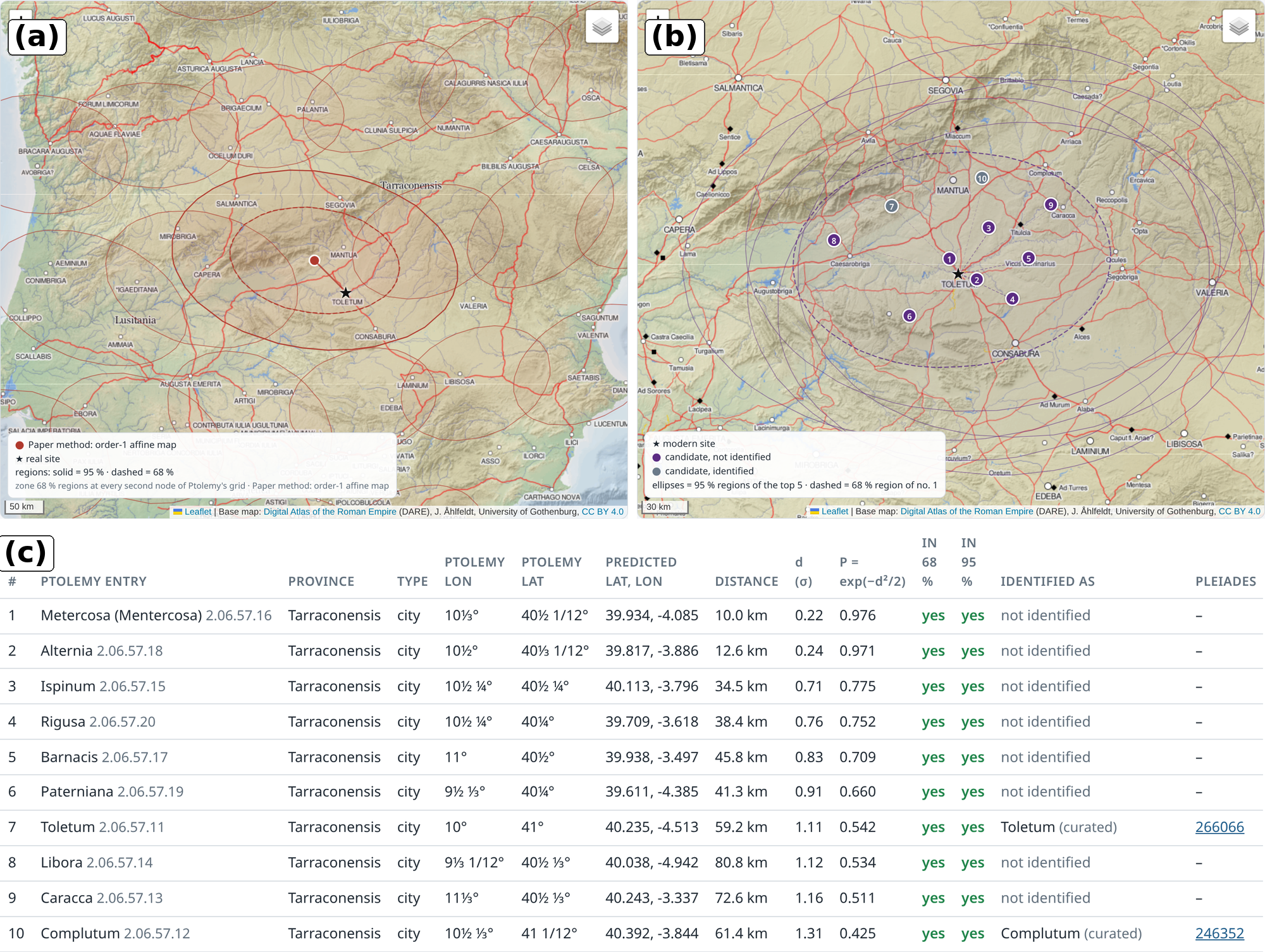}
\caption{The browser calculator with the model of the 98 towns. (a) Forward conversion of the Toletum entry (10\textdegree{} E, 41\textdegree{} N): the regions are centred on its predicted position (dot), the solid one is the 95\% region and the dashed one the 68\% region; the real Toledo (star) lies inside both. (b) The reverse question, the candidate finder for the modern site of Toledo (star): the numbered dots are the predicted positions of the Ptolemaic entries, the solid ellipses are the 95\% regions of the five best-ranked entries and the dashed ellipse is the 68\% region of the first-ranked entry (Metercosa), not of Toletum. (c) The ranking of the finder by the Mahalanobis distance $d$ of the site from each entry's prediction, with $P$ and whether the site falls inside each entry's 68\% and 95\% regions: Toletum is seventh ($d=1.11$), inside both, as in (a). Base map: Digital Atlas of the Roman Empire (CC BY 4.0). \mapnote}\label{fig:calculator}
\end{figure*}

\subsection{Extension to 241 places with less certain identifications}
The selection of Section~\ref{sec:materials} leaves out many places whose modern location is proposed but less secure. To see what they would add, the same method (order-1 map, zone $\Sigma$, conformal 68\% and 95\% regions) was refitted and validated on 241 places of \emph{Geography} II.4--6: the 98 towns and \numExtNAdded{} further settlements, river mouths and capes of the open catalogue \cite{Grasshoff2019}, with the identifications of the Basel edition \cite{Stueckelberger2006} matched to Pleiades \cite{Pleiades2016,Hotham2026} (\numExtNCertain{} certain, \numExtNProbable{} probable and \numExtNUncertain{} uncertain matches). These places are validated in the same way, but against a less certain reference: a wrong identification appears as a large error. The LOO error rises from \numNinetyeightLoo{} to \numExtLoo{} km and the spatial-block error from \numNinetyeightBlock{} to \numExtBlock{} km (Table~\ref{tab:extension}); the added places are predicted with \numExtMaeAdded{} km, against \numExtMaeOrig{} km for the 98 towns within the same fit. The ellipse grows (\numExtAxisA{} $\times$ \numExtAxisB{} km) and its 1$\sigma$ core over-covers (\numExtCovOne\%), and the conformal regions keep their coverage (\numExtCovSixtyEight\% and \numExtCovNinetyFive\%) only by changing shape, the 68\% radius shrinking to \numExtQSixtyEight$\sigma$ and the 95\% radius widening to \numExtQnf$\sigma$: the error distribution of the larger set is no longer a single bivariate normal, as expected from a mixture of good and doubtful identifications. More places therefore do not give a better description of Ptolemy's error, which supports the conservative selection of the 98.

The extension also clarifies the spatial structure. Kriging the order-1 residuals of the neighbours (generalised least squares with an exponential covariance) lowers the LOO error of the 98 towns to \numNinetyeightKrigSite{} km when the kriging weights are computed at each town's true site, but gives \numNinetyeightKrigPred{} km, no better than the plain map, when they are computed at the predicted position, the only one available for an unidentified place. The gain at the true site reflects the short-range correlation of the errors (range about \numVgRange{} km, less than the typical error) rather than a usable correction. On the denser 241 places, kriging at the predicted position does help (\numExtKrigPred{} km, \numExtKrigSite{} km at the true site), but that gain is measured against the less certain reference. Kriging is therefore not part of the method.

\begin{table}[!htbp]
\centering
\caption{The paper method (order-1 map, zone-local 68\,\% and 95\,\% conformal regions) on the 98 selected cities and on 241 places: the 98 and 143 more places of \emph{Geography} II.4--6 whose identifications are less certain. Errors are leave-one-out except the spatial-block row (10 $k$-means blocks); coverages are nested leave-one-out. The kriging rows correct the order-1 position with the residuals of the neighbours; with the weights at the true site the test needs the answer and cannot be used for an unidentified place.}
\label{tab:extension}
\small
\begin{adjustbox}{max width=\linewidth}
\begin{tabular}{lrr}
\toprule
 & 98 cities & 241 places \\
\midrule
Leave-one-out mean error (km) & 68.1 & 72.0 \\
Spatial-block mean error (km) & 71.5 & 77.6 \\
68\,\% region coverage (\%) & 68.4 & 68.5 \\
95\,\% region coverage (\%) & 95.9 & 95.4 \\
68\,\% radius $q_{68}$ ($\sigma$ units) & 1.58 & 1.37 \\
95\,\% radius $q_{95}$ ($\sigma$ units) & 2.68 & 3.05 \\
Kriging at the true site, oracle (km) & 61.0 & 53.7 \\
Kriging at the predicted position (km) & 70.6 & 62.6 \\
Variogram range (km) & 30 & 64 \\
\bottomrule
\end{tabular}\end{adjustbox}
\end{table}

\subsection{The calculator}
The calculator (Fig.~\ref{fig:calculator}) converts a Ptolemaic coordinate pair into the modern position with its 68\% and 95\% regions, draws the zones and Ptolemy's graticule, and, in reverse, ranks the Ptolemaic entries whose predicted position is closest to a modern site by $d$ and $P$. The model of the 98 towns is the default and is labelled as the one validated here; models fitted on the 241 places and on the provinces of the whole \emph{Geography} are offered as labelled extensions. The finder uses the catalogue values of \cite{Grasshoff2019}, which for a few entries differ from M\"uller's; another reading can be typed into the forward conversion.

%======================================================================
\section{Discussion}\label{sec:discussion}

\subsection{What the validation says}
The linear transformation proposed for site location in \cite{Romera2020} survives every test that matters for prediction. Higher orders reduce the in-sample residuals, and order 3 even lowers the LOO error by about 2 km, but the gain turns into a loss of up to 15 km as soon as the town to be predicted is not surrounded by control towns; model choice for historical coordinates should rest on spatially structured validation, not on in-sample fit or random cross-validation alone \cite{Roberts2017}. The standard ellipse used in \cite{Romera2020,Romera2025} is calibrated where it is meant to be used: a 1$\sigma$ ellipse built without a town contains that town with the advertised probability. To our knowledge, this is the first out-of-sample confirmation of the bivariate normal reading of Ptolemy's errors for Hispania. The joint fit adds the correlation of the two error components, which tilts the ellipse, and the zones show how its size and orientation change over the peninsula.

\subsection{Heavy tails and why the 95\% region is conformal}
The assumptions fail in one way that matters: the tails. A few towns are far more wrong than a Gaussian allows, probably because of copying errors or misplaced reference points rather than of the systematic distortion \cite{Marx2011,Defaux2017}. In the core this is irrelevant, as the 1$\sigma$ coverage shows, but the Gaussian 95\% ellipse is too small. The conformal regions repair this without assuming any error law; at 95\% the price is a radius of \numQnfA$\sigma$ instead of \numGaussK$\sigma$, about \numAreaRatioLocal{} times the area, and the region is equally calibrated under spatial blocks. The 68\% region is calibrated under LOO but under-covers under spatial blocks, so for a town far from the control set it is optimistic. We therefore recommend the conformal 68\% region as the description of the typical error, the score $P$ for comparing candidates, and the conformal 95\% region as the zone outside which a proposed site needs an explanation.

\subsection{What the regions mean for identification}
The 95\% region represents the conventional confidence region used for statistical inference; candidate locations falling outside it can be considered statistically incompatible with the predicted position at the 5\% significance level.

The 68\% region defines a more restrictive zone around the predicted location and may be regarded as positive supporting evidence for candidates located within it.

Here both regions are conformal (\numQSixtyEightA$\sigma$ and \numQnfA$\sigma$) and cover \numCovSixtyEightA\% and \numCovNinetyFiveA\% of the held-out towns. The two regions work in opposite directions. Being outside the 68\% region does not exclude a candidate: about one true site in three lies outside it. The four Laminium candidates beyond it are therefore less supported than Daimiel or Argamasilla de Alba, but none is excluded, since all lie inside the 95\% region; only a candidate outside that region is incompatible with the entry, unless the entry itself is in doubt. Conversely, many sites can be compatible with the same entry, as for Intercatia, so the region is a search region, not a location. The value of $P$ lies in comparing candidates on a common, validated scale, which turns the geographic argument of \cite{Romera2025} into a reproducible number that can be combined with itinerary distances and road networks analysed in GIS \cite{ArguellesAlvarez2025,CarrerasMonfort2025}, epigraphic and archaeological evidence \cite{GonzalezNieto2026}, and landscape evidence.

\subsection{Limitations}
Ninety-eight towns are few for estimating local covariances, which is why the zone covariances are shrunk to the global one and why the zones are restricted to the area of the control set. Neighbouring residuals are weakly dependent; the conformal guarantee assumes exchangeability, and its coverage under spatial blocks is the relevant check. The analysis inherits the identifications of the control set: a mistaken identification would appear as a large residual and widen the regions, as the extension to 241 places shows. The models of the calculator for the provinces of the whole \emph{Geography} are not evaluated in this paper.

%======================================================================
\section{Conclusions}\label{sec:conclusions}
Ptolemy's coordinates of Roman Hispania can be translated to modern positions with a simple linear transformation, and the uncertainty of the result can be stated reliably. Tested on 98 securely identified towns, more complex transformations do not predict better where it matters, the assumptions of the linear model hold except for heavier-than-normal tails, and the core of the errors is Gaussian. A position derived from Ptolemy has an error ellipse of about \numAxisA{} by \numAxisB{} km, longer east--west; the true site lies inside a conformal 68\% region of \numQSixtyEightA$\sigma$ for \numCovSixtyEightA\% of the towns and inside a 95\% region of \numQnfA$\sigma$ for \numCovNinetyFiveA\%. Heritage researchers who weigh proposals for a lost site can use the map of zones, the two regions and the probability $P$ as a validated piece of geographic evidence, alongside the archaeological, epigraphic and itinerary evidence.

%======================================================================
\section*{Data availability}
The 98 control towns with their coordinates, the code of the analysis and the calculator are openly available at \url{https://github.com/samtzai/roman_cities} and archived on Zenodo (\href{https://doi.org/10.5281/zenodo.25027782}{doi:10.5281/zenodo.25027782}) \cite{PiconCode}; the calculator runs at \url{https://samtzai.github.io/roman_cities/} \cite{PiconCalc}.

\section*{Declaration of generative AI and AI-assisted technologies in the manuscript preparation process}
During the preparation of this work the authors used Grok Bot, an AI assistant, to help write and test the analysis code and the calculator and to edit the language of the manuscript. After using this tool, the authors reviewed and edited the content as needed and take full responsibility for the content of the publication. No figure or image was produced with generative AI; all figures are plotted directly from the data by the analysis pipeline, and Fig.~\ref{fig:calculator} is a screenshot of the calculator.

\section*{CRediT authorship contribution statement}
\textbf{Jes\'us M. Romera:} Conceptualization, Investigation, Data curation, Writing -- original draft, Writing -- review \& editing.
\textbf{Irantzu \'Alvarez:} Investigation, Data curation, Validation, Writing -- review \& editing.
\textbf{Artzai Pic\'on:} Conceptualization, Methodology, Software, Formal analysis, Visualization, Writing -- original draft, Writing -- review \& editing.

\section*{Funding}
A.~Pic\'on carried out this work in his own time; his contribution received no specific funding. J.\,M.~Romera and I.~\'Alvarez were supported by the Basque Government through the SAREN research group (IT1954-26).

\section*{Declaration of competing interest}
The authors declare that they have no known competing financial interests or personal relationships that could have appeared to influence the work reported in this paper.

\bibliographystyle{elsarticle-num}
\bibliography{references}

%======================================================================
% Supplementary material (supplementary.tex of the JCH submission), numbered S1, S2, ...
\clearpage
\section*{Supplementary material}\label{sec:supplement}
\setcounter{section}{0}\setcounter{figure}{0}\setcounter{table}{0}
\renewcommand{\thesection}{S\arabic{section}}\renewcommand{\theHsection}{S\arabic{section}}
\renewcommand{\thefigure}{S\arabic{figure}}\renewcommand{\theHfigure}{S\arabic{figure}}
\renewcommand{\thetable}{S\arabic{table}}\renewcommand{\theHtable}{S\arabic{table}}
\renewcommand{\floatpagefraction}{0.5}\renewcommand{\dblfloatpagefraction}{0.5}
All numbers, tables and figures below are written by the open analysis pipeline (stages \texttt{paper\_*}); tables and figures are numbered in the order of their first mention in the main text.

\section{The 98 control towns}
\begin{figure}[!tbp]
\centering
\includegraphics[width=\columnwidth]{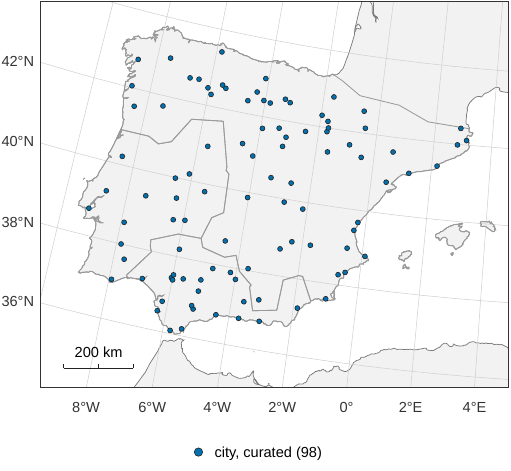}
\caption{The 98 control towns at their modern sites, with approximate provincial outlines. Equal-area projection. \mapnote}\label{fig:s-data}
\end{figure}

Fig.~\ref{fig:s-data} shows the 98 control towns and Table~\ref{tab:s-places} their coordinates. Their modern coordinates (WGS84) were read from Google Maps.

% 5p layout: xtabular (flows across both columns) instead of longtable, which needs one-column mode.
\newpage % start the list at the top of a column
\begingroup\fontsize{6}{7.2}\selectfont\setlength{\tabcolsep}{2pt}
\topcaption{The 98 control cities: catalogue number (Basel edition), province, Ptolemaic and modern coordinates (decimal degrees). Every town meets at least one of the three selection conditions (itinerary distances, epigraphy, toponymic continuity); no per-town breakdown is given.}\label{tab:s-places}
\tablefirsthead{\toprule
City & Cat. & Province & $\lambda_P$ & $\varphi_P$ & Lon. & Lat. \\
\midrule}
\tablehead{\toprule
City & Cat. & Province & $\lambda_P$ & $\varphi_P$ & Lon. & Lat. \\
\midrule}
\tabletail{\midrule}\tablelasttail{}
\begin{xtabular}{lllrrrr}
Onuba Listuria & 2.04.05.04 & Baetica & 4.667 & 37.333 & -6.950 & 37.250 \\
Baelo & 2.04.05.13 & Baetica & 6.250 & 36.083 & -5.767 & 36.083 \\
Cartaia & 2.04.06.05 & Baetica & 7.500 & 36.167 & -5.417 & 36.183 \\
Malaca & 2.04.07.05 & Baetica & 8.833 & 37.500 & -4.417 & 36.717 \\
Sex & 2.04.07.07 & Baetica & 9.750 & 37.250 & -3.683 & 36.733 \\
Abdara & 2.04.07.10 & Baetica & 10.750 & 37.167 & -3.017 & 36.750 \\
Baria & 2.04.08.03 & Baetica & 11.750 & 37.167 & -1.867 & 37.250 \\
Corduba & 2.04.11.01 & Baetica & 9.333 & 38.083 & -4.767 & 37.883 \\
Obulcum & 2.04.11.03 & Baetica & 10.167 & 38.000 & -4.180 & 37.870 \\
Tucci & 2.04.11.08 & Baetica & 8.000 & 37.167 & -3.983 & 37.717 \\
Iliberris & 2.04.11.22 & Baetica & 11.000 & 37.667 & -3.600 & 37.183 \\
Asta & 2.04.12.14 & Baetica & 6.000 & 37.000 & -6.183 & 36.783 \\
Italica & 2.04.13.01 & Baetica & 7.000 & 38.000 & -6.033 & 37.433 \\
Regina & 2.04.13.11 & Baetica & 7.167 & 38.917 & -5.950 & 38.200 \\
Ilipa Magna & 2.04.13.15 & Baetica & 7.667 & 38.167 & -5.983 & 37.517 \\
Hispalis & 2.04.14.01 & Baetica & 7.250 & 37.833 & -5.983 & 37.383 \\
Ursone & 2.04.14.05 & Baetica & 7.500 & 37.083 & -5.100 & 37.233 \\
Astigis & 2.04.14.10 & Baetica & 8.250 & 38.333 & -5.083 & 37.533 \\
Carmonia & 2.04.14.11 & Baetica & 8.167 & 38.000 & -5.650 & 37.467 \\
Arunda & 2.04.15.03 & Baetica & 6.500 & 38.833 & -5.167 & 36.750 \\
Acinippo & 2.04.15.05 & Baetica & 6.500 & 38.417 & -5.230 & 36.830 \\
Gadira & 2.04.16.03 & Baetica & 5.167 & 36.167 & -6.283 & 36.517 \\
Ossonoba & 2.05.03.05 & Lusitania & 3.000 & 37.833 & -7.917 & 37.050 \\
Oliosipum & 2.05.04.03 & Lusitania & 5.167 & 40.250 & -9.133 & 38.700 \\
Pax Julia & 2.05.05.04 & Lusitania & 5.333 & 39.000 & -7.850 & 38.000 \\
Myrtilis Iulia & 2.05.05.05 & Lusitania & 5.250 & 38.750 & -7.650 & 37.633 \\
Aeminium & 2.05.07.09 & Lusitania & 7.333 & 41.000 & -8.433 & 40.217 \\
Scalabis & 2.05.07.12 & Lusitania & 6.000 & 40.917 & -8.700 & 39.250 \\
Caurium & 2.05.08.02 & Lusitania & 6.667 & 40.000 & -6.533 & 39.983 \\
Ammaia & 2.05.08.07 & Lusitania & 7.000 & 39.333 & -7.383 & 39.367 \\
Ebura & 2.05.08.08 & Lusitania & 7.000 & 39.083 & -7.900 & 38.567 \\
Norba Caesarina & 2.05.08.09 & Lusitania & 7.833 & 39.917 & -6.367 & 39.483 \\
Emerita & 2.05.08.11 & Lusitania & 8.000 & 39.500 & -6.333 & 38.917 \\
Metellinum Gemellina & 2.05.08.14 & Lusitania & 8.500 & 39.500 & -5.950 & 38.967 \\
Salmantica & 2.05.09.04 & Lusitania & 8.833 & 41.833 & -5.667 & 40.967 \\
Augustobriga & 2.05.09.05 & Lusitania & 8.000 & 41.250 & -5.483 & 39.800 \\
Capara & 2.05.09.07 & Lusitania & 8.500 & 41.000 & -6.100 & 40.167 \\
Lucentum & 2.06.14.02 & Tarraconensis & 12.167 & 37.500 & -0.483 & 38.350 \\
Cartago Nova & 2.06.14.03 & Tarraconensis & 12.250 & 37.917 & -1.000 & 37.600 \\
Dianium & 2.06.15.04 & Tarraconensis & 15.750 & 39.500 & 0.100 & 38.833 \\
Tarraco & 2.06.17.02 & Tarraconensis & 16.333 & 40.667 & 1.250 & 41.117 \\
Barcino & 2.06.18.02 & Tarraconensis & 17.250 & 41.000 & 2.183 & 41.383 \\
Emporiae & 2.06.20.03 & Tarraconensis & 18.750 & 42.333 & 3.117 & 42.117 \\
Iria Flavia & 2.06.24.02 & Tarraconensis & 6.417 & 44.500 & -8.650 & 42.750 \\
Lucus Augusta & 2.06.24.03 & Tarraconensis & 7.417 & 44.417 & -7.550 & 42.983 \\
Lucus Asturum & 2.06.28.02 & Tarraconensis & 11.000 & 45.000 & -5.817 & 43.433 \\
Lanciati & 2.06.29.01 & Tarraconensis & 9.333 & 43.500 & -5.433 & 42.533 \\
Bergidum Flavium & 2.06.29.04 & Tarraconensis & 8.500 & 44.167 & -6.733 & 42.600 \\
Interamnio Flavio & 2.06.29.05 & Tarraconensis & 9.000 & 44.000 & -6.417 & 42.617 \\
Legio & 2.06.29.06 & Tarraconensis & 9.000 & 43.500 & -5.567 & 42.600 \\
Bedunia & 2.06.31.02 & Tarraconensis & 9.833 & 44.417 & -5.900 & 42.300 \\
Asturica Augusta & 2.06.36.02 & Tarraconensis & 9.500 & 44.000 & -6.050 & 42.450 \\
Bracara Augusta & 2.06.39.04 & Tarraconensis & 6.000 & 43.667 & -8.417 & 41.550 \\
Aqua Flaviae & 2.06.40.02 & Tarraconensis & 6.500 & 43.417 & -7.450 & 41.733 \\
Tudae & 2.06.45.02 & Tarraconensis & 8.333 & 42.750 & -8.650 & 42.050 \\
Lacobriga & 2.06.50.07 & Tarraconensis & 10.333 & 43.333 & -4.600 & 42.333 \\
Rauda & 2.06.50.12 & Tarraconensis & 9.333 & 42.583 & -3.933 & 41.700 \\
Cauca & 2.06.50.17 & Tarraconensis & 10.000 & 42.333 & -4.517 & 41.217 \\
Juliobriga & 2.06.51.09 & Tarraconensis & 12.167 & 44.000 & -4.117 & 42.983 \\
Pisoraca & 2.06.52.03 & Tarraconensis & 11.500 & 43.500 & -4.333 & 42.600 \\
Deobrigula & 2.06.52.04 & Tarraconensis & 11.833 & 43.417 & -3.817 & 42.383 \\
Segisamon & 2.06.52.06 & Tarraconensis & 12.000 & 43.167 & -4.050 & 42.417 \\
Segisamunculum & 2.06.53.04 & Tarraconensis & 13.000 & 43.917 & -3.133 & 42.483 \\
Birovesca & 2.06.53.05 & Tarraconensis & 12.500 & 43.500 & -3.317 & 42.550 \\
Clunia & 2.06.56.05 & Tarraconensis & 11.000 & 42.000 & -3.367 & 41.783 \\
Termes & 2.06.56.06 & Tarraconensis & 11.500 & 42.417 & -3.150 & 41.333 \\
Uxama Argaila & 2.06.56.07 & Tarraconensis & 11.500 & 42.000 & -3.083 & 41.583 \\
Numantia & 2.06.56.11 & Tarraconensis & 12.500 & 41.833 & -2.450 & 41.817 \\
Segovia & 2.06.56.12 & Tarraconensis & 13.500 & 42.417 & -4.100 & 40.950 \\
Toletum & 2.06.57.11 & Tarraconensis & 10.000 & 41.000 & -4.033 & 39.867 \\
Complutum & 2.06.57.12 & Tarraconensis & 10.833 & 41.083 & -3.367 & 40.483 \\
Turiasso & 2.06.58.03 & Tarraconensis & 13.500 & 41.833 & -1.717 & 41.900 \\
Bilbilis & 2.06.58.05 & Tarraconensis & 13.750 & 41.500 & -1.600 & 41.383 \\
Ercavica & 2.06.58.10 & Tarraconensis & 12.333 & 40.750 & -2.667 & 40.433 \\
Segobriga & 2.06.58.11 & Tarraconensis & 13.500 & 40.667 & -2.800 & 39.917 \\
Valeria & 2.06.58.15 & Tarraconensis & 12.500 & 40.417 & -2.150 & 39.817 \\
Sisapone & 2.06.59.04 & Tarraconensis & 10.000 & 39.917 & -4.520 & 38.650 \\
Libisosa & 2.06.59.09 & Tarraconensis & 11.417 & 39.500 & -2.350 & 38.933 \\
Castulo & 2.06.59.10 & Tarraconensis & 9.500 & 39.000 & -3.633 & 38.050 \\
Mentesa Oretana & 2.06.59.12 & Tarraconensis & 10.417 & 39.000 & -2.700 & 38.700 \\
Saltiga & 2.06.61.06 & Tarraconensis & 12.000 & 39.500 & -1.730 & 38.920 \\
Acci & 2.06.61.17 & Tarraconensis & 11.750 & 37.583 & -3.133 & 37.300 \\
Valentia & 2.06.62.03 & Tarraconensis & 14.000 & 39.083 & -0.367 & 39.467 \\
Saitabis & 2.06.62.04 & Tarraconensis & 13.167 & 39.000 & -0.517 & 38.983 \\
Illicis & 2.06.62.06 & Tarraconensis & 12.333 & 38.500 & -0.700 & 38.267 \\
Caesaraugusta & 2.06.63.04 & Tarraconensis & 14.500 & 41.500 & -0.883 & 41.650 \\
Saguntum & 2.06.63.15 & Tarraconensis & 14.583 & 39.333 & -0.267 & 39.683 \\
Dertosa & 2.06.64.08 & Tarraconensis & 15.250 & 40.000 & 0.517 & 40.817 \\
Pompaelo & 2.06.67.03 & Tarraconensis & 15.000 & 43.750 & -1.650 & 42.817 \\
Iacca & 2.06.67.08 & Tarraconensis & 15.500 & 43.250 & -0.533 & 42.567 \\
Gracurris & 2.06.67.09 & Tarraconensis & 15.000 & 43.000 & -1.733 & 42.167 \\
Calagorina & 2.06.67.10 & Tarraconensis & 14.667 & 42.917 & -1.967 & 42.300 \\
Cascantum & 2.06.67.11 & Tarraconensis & 15.000 & 42.750 & -1.683 & 42.000 \\
Celsa & 2.06.68.03 & Tarraconensis & 16.000 & 42.750 & -0.430 & 41.370 \\
Osca & 2.06.68.07 & Tarraconensis & 16.000 & 42.500 & -0.417 & 42.133 \\
Ilerda & 2.06.68.11 & Tarraconensis & 15.583 & 41.417 & 0.633 & 41.617 \\
Gerunda & 2.06.70.05 & Tarraconensis & 17.917 & 42.250 & 2.817 & 41.983 \\
Iuncaria & 2.06.73.03 & Tarraconensis & 18.500 & 42.333 & 2.883 & 42.417 \\
\bottomrule
\end{xtabular}
\endgroup

\section{Assumption tests}
Table~\ref{tab:assumptions} summarises the tests of the order-1 map and Table~\ref{tab:s-tests} lists all \numNTests{} of them with raw and Holm-adjusted $p$-values. Durbin--Watson statistics range from 1.73 to 2.08 over the three orderings and both equations; the variance inflation factor of both predictors is 1.13 and the condition number of the centred design 3.8. Skewness is $-0.44$ (longitude) and $-0.29$ (latitude); excess kurtosis 0.43 and 0.29. The two rejections after Holm's correction are RESET with a cubic term in latitude ($p=\numResetLatp$) and Mardia's kurtosis ($p=\numMardiaKp$).

\begin{table*}[!t]
\centering
\caption{Assumptions of the order-1 map: $p$-values per equation, raw and Holm-adjusted over the 45 tests of the battery (full list in the supplementary material).}
\label{tab:assumptions}
\begin{adjustbox}{max width=\linewidth}
\begin{tabular}{llrrrr}
\toprule
Family & Test & lat $p$ & lat Holm & lon $p$ & lon Holm \\
\midrule
linearity & Rainbow & 0.206 & 0.617 & 0.742 & 1.000 \\
linearity & Harvey-Collier & 0.128 & 0.510 & 0.070 & 0.367 \\
linearity & RESET (power 2) & 0.819 & 1.000 & 0.024 & 0.171 \\
linearity & RESET (power 3) & 0.003 & 0.024 & 0.061 & 0.367 \\
normality & Shapiro-Wilk & 0.609 & 0.853 & 0.222 & 0.703 \\
normality & Jarque-Bera & 0.426 & 0.853 & 0.141 & 0.703 \\
homoscedasticity & Breusch-Pagan & 0.299 & 1.000 & 0.620 & 1.000 \\
homoscedasticity & White & 0.491 & 1.000 & 0.382 & 1.000 \\
homoscedasticity & Goldfeld-Quandt & 0.980 & 1.000 & 0.851 & 1.000 \\
independence & Ljung-Box lag 1 (catalogue order) & 0.328 & 1.000 & 0.257 & 1.000 \\
independence & Runs test (catalogue order) & 0.310 & 1.000 & 0.310 & 1.000 \\
bivariate normality & Mardia skewness & \multicolumn{4}{c}{$p=0.051$, Holm 0.304} \\
bivariate normality & Mardia kurtosis & \multicolumn{4}{c}{$p=0.001$, Holm 0.010} \\
bivariate normality & Henze-Zirkler & \multicolumn{4}{c}{$p=0.166$, Holm 0.703} \\
\bottomrule
\end{tabular}\end{adjustbox}
\end{table*}

\begin{table*}[!t]
\centering
\caption{Full battery of assumption tests of the order-1 map.}
\label{tab:s-tests}
\begin{adjustbox}{max width=\linewidth,max totalheight=0.85\textheight}
\begin{tabular}{lllrrr}
\toprule
Family & Test & Coord. & Statistic & $p$ & Holm \\
\midrule
linearity & Rainbow & lon & 0.828 & 0.742 & 1.000 \\
linearity & Harvey-Collier & lon & 1.835 & 0.070 & 0.367 \\
linearity & RESET (power 2) & lon & 5.229 & 0.024 & 0.171 \\
linearity & RESET (power 3) & lon & 2.880 & 0.061 & 0.367 \\
normality & Shapiro-Wilk & lon & 0.983 & 0.222 & 0.703 \\
normality & Jarque-Bera & lon & 3.924 & 0.141 & 0.703 \\
homoscedasticity & Breusch-Pagan & lon & 0.957 & 0.620 & 1.000 \\
homoscedasticity & White & lon & 5.286 & 0.382 & 1.000 \\
homoscedasticity & Goldfeld-Quandt & lon & 0.734 & 0.851 & 1.000 \\
independence & Ljung-Box lag 1 (catalogue order) & lon & 1.283 & 0.257 & 1.000 \\
independence & Ljung-Box lag 5 (catalogue order) & lon & 4.286 & 0.509 & 1.000 \\
independence & Ljung-Box lag 10 (catalogue order) & lon & 9.340 & 0.500 & 1.000 \\
independence & Runs test (catalogue order) & lon & -1.015 & 0.310 & 1.000 \\
independence & Ljung-Box lag 1 (lon order) & lon & 1.569 & 0.210 & 1.000 \\
independence & Ljung-Box lag 5 (lon order) & lon & 3.255 & 0.661 & 1.000 \\
independence & Ljung-Box lag 10 (lon order) & lon & 10.072 & 0.434 & 1.000 \\
independence & Runs test (lon order) & lon & -0.812 & 0.417 & 1.000 \\
independence & Ljung-Box lag 1 (lat order) & lon & 0.002 & 0.962 & 1.000 \\
independence & Ljung-Box lag 5 (lat order) & lon & 3.254 & 0.661 & 1.000 \\
independence & Ljung-Box lag 10 (lat order) & lon & 5.178 & 0.879 & 1.000 \\
independence & Runs test (lat order) & lon & -0.406 & 0.685 & 1.000 \\
linearity & Rainbow & lat & 1.273 & 0.206 & 0.617 \\
linearity & Harvey-Collier & lat & 1.537 & 0.128 & 0.510 \\
linearity & RESET (power 2) & lat & 0.052 & 0.819 & 1.000 \\
linearity & RESET (power 3) & lat & 6.165 & 0.003 & 0.024 \\
normality & Shapiro-Wilk & lat & 0.989 & 0.609 & 0.853 \\
normality & Jarque-Bera & lat & 1.705 & 0.426 & 0.853 \\
homoscedasticity & Breusch-Pagan & lat & 2.412 & 0.299 & 1.000 \\
homoscedasticity & White & lat & 4.414 & 0.491 & 1.000 \\
homoscedasticity & Goldfeld-Quandt & lat & 0.542 & 0.980 & 1.000 \\
independence & Ljung-Box lag 1 (catalogue order) & lat & 0.956 & 0.328 & 1.000 \\
independence & Ljung-Box lag 5 (catalogue order) & lat & 3.054 & 0.692 & 1.000 \\
independence & Ljung-Box lag 10 (catalogue order) & lat & 8.707 & 0.560 & 1.000 \\
independence & Runs test (catalogue order) & lat & -1.015 & 0.310 & 1.000 \\
independence & Ljung-Box lag 1 (lon order) & lat & 0.190 & 0.663 & 1.000 \\
independence & Ljung-Box lag 5 (lon order) & lat & 1.257 & 0.939 & 1.000 \\
independence & Ljung-Box lag 10 (lon order) & lat & 6.934 & 0.732 & 1.000 \\
independence & Runs test (lon order) & lat & -0.203 & 0.839 & 1.000 \\
independence & Ljung-Box lag 1 (lat order) & lat & 0.155 & 0.694 & 1.000 \\
independence & Ljung-Box lag 5 (lat order) & lat & 4.032 & 0.545 & 1.000 \\
independence & Ljung-Box lag 10 (lat order) & lat & 9.767 & 0.461 & 1.000 \\
independence & Runs test (lat order) & lat & -1.218 & 0.223 & 1.000 \\
normality & Mardia skewness & joint & 9.453 & 0.051 & 0.304 \\
normality & Mardia kurtosis & joint & 3.195 & 0.001 & 0.010 \\
normality & Henze-Zirkler & joint & 0.761 & 0.166 & 0.703 \\
\bottomrule
\end{tabular}\end{adjustbox}
\end{table*}

\begin{figure*}[!t]
\centering
\includegraphics[width=\textwidth]{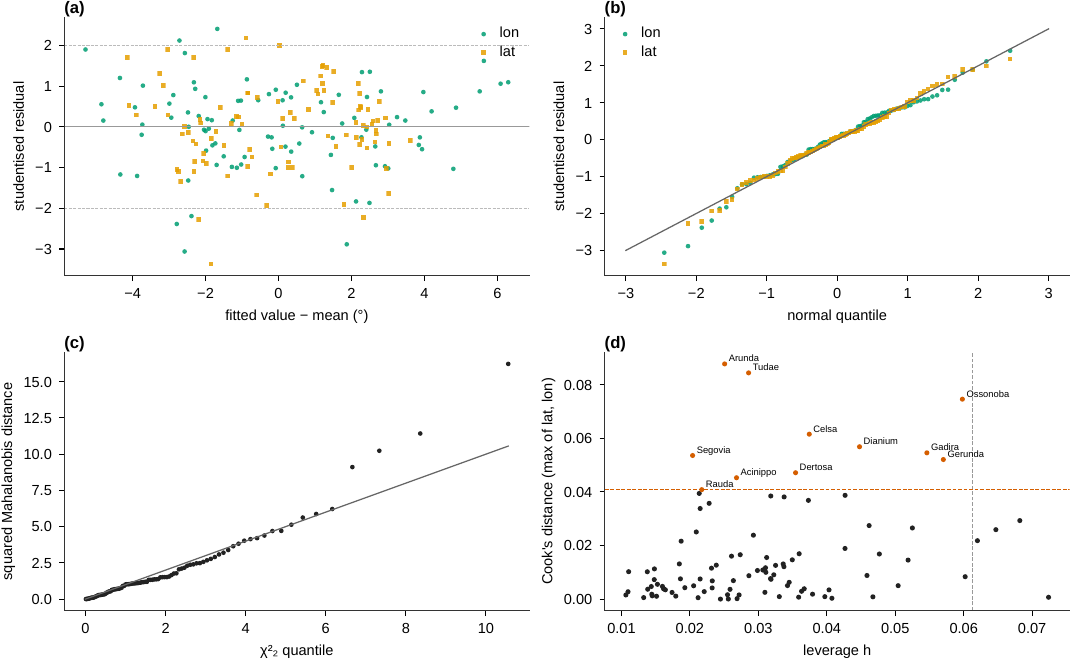}
\caption{Residual diagnostics of the order-1 map. (a) Studentised residuals against centred fitted values. (b) Normal quantile plot of the studentised residuals. (c) Squared Mahalanobis distances of the bivariate residuals against $\chi^2_2$ quantiles. (d) Cook's distance (maximum of both equations) against leverage; dashed lines: $4/n$ and $2p/n$; labelled towns exceed $4/n$.}\label{fig:s-diag}
\end{figure*}

\section{Coefficients, robust fits and influence}
\begin{table*}[!t]
\centering
\caption{Coefficients of the order-1 map on centred Ptolemaic coordinates ($x=\lambda_P-10$, $y=\varphi_P-40$) and their standard errors; robust M-estimates.}
\label{tab:s-coefs}
\begin{adjustbox}{max width=\linewidth}
\begin{tabular}{llrrrrrrr}
\toprule
Eq. & Term & OLS & s.e. & HC3 & Bootstrap & Jackknife & Huber & Tukey \\
\midrule
lat & intercept & 39.4268 & 0.0449 & 0.0480 & 0.0470 & 0.0477 & 39.4296 & 39.4406 \\
lat & x & 0.1067 & 0.0134 & 0.0138 & 0.0138 & 0.0138 & 0.1075 & 0.1049 \\
lat & y & 0.8085 & 0.0194 & 0.0175 & 0.0173 & 0.0174 & 0.8123 & 0.8100 \\
lon & intercept & -4.1568 & 0.0764 & 0.0785 & 0.0769 & 0.0781 & -4.1359 & -4.1310 \\
lon & x & 0.8376 & 0.0227 & 0.0245 & 0.0241 & 0.0243 & 0.8398 & 0.8371 \\
lon & y & -0.3560 & 0.0330 & 0.0297 & 0.0288 & 0.0295 & -0.3508 & -0.3476 \\
\bottomrule
\end{tabular}\end{adjustbox}
\end{table*}

\begin{figure*}[!t]
\centering
\includegraphics[width=\textwidth]{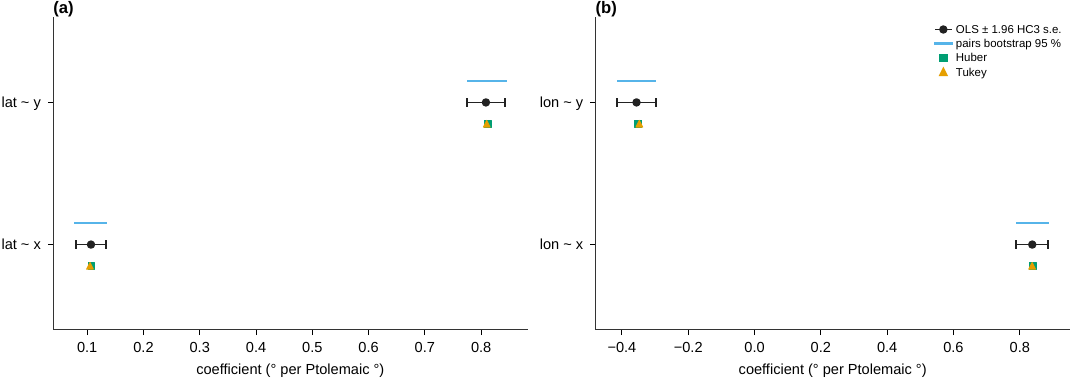}
\caption{Slope coefficients of the order-1 map for latitude (a) and longitude (b): OLS with $\pm1.96$ HC3 standard errors, 95\% pairs-bootstrap interval (2000 resamples) and Huber and Tukey M-estimates.}\label{fig:s-influence}
\end{figure*}

\numNInfluential{} towns exceed Cook's distance $4/n$ in at least one equation (Arunda, Acinippo, Gadira, Ossonoba, Dianium, Tudae, Rauda, Segovia, Dertosa, Celsa and Gerunda); excluding them from every training set gives a leave-one-out error of \numLooNoInfl{} km for all 98 towns, against \numLooMaeA{} km.

\section{Spatial dependence}
\begin{table}[!htbp]
\centering
\caption{Moran's $I$ of the order-1 residuals (degrees) under $k$-nearest-neighbour and distance-band weights.}
\label{tab:s-moran}
\begin{adjustbox}{max width=\linewidth}
\begin{tabular}{llrrr}
\toprule
Weights & Residual & Moran's $I$ & $z$ & $p$ (9999 perm.) \\
\midrule
knn4 & lat & 0.073 & 1.27 & 0.105 \\
knn4 & lon & 0.133 & 2.19 & 0.022 \\
knn8 & lat & 0.056 & 1.45 & 0.082 \\
knn8 & lon & 0.098 & 2.36 & 0.020 \\
knn12 & lat & 0.026 & 1.00 & 0.157 \\
knn12 & lon & 0.050 & 1.67 & 0.063 \\
band50 & lat & 0.078 & 0.58 & 0.280 \\
band50 & lon & 0.424 & 2.85 & 0.003 \\
band100 & lat & 0.074 & 1.10 & 0.136 \\
band100 & lon & 0.157 & 2.19 & 0.019 \\
band150 & lat & 0.037 & 0.95 & 0.164 \\
band150 & lon & 0.097 & 2.15 & 0.027 \\
\bottomrule
\end{tabular}\end{adjustbox}
\end{table}

\begin{figure*}[!t]
\centering
\includegraphics[width=\textwidth]{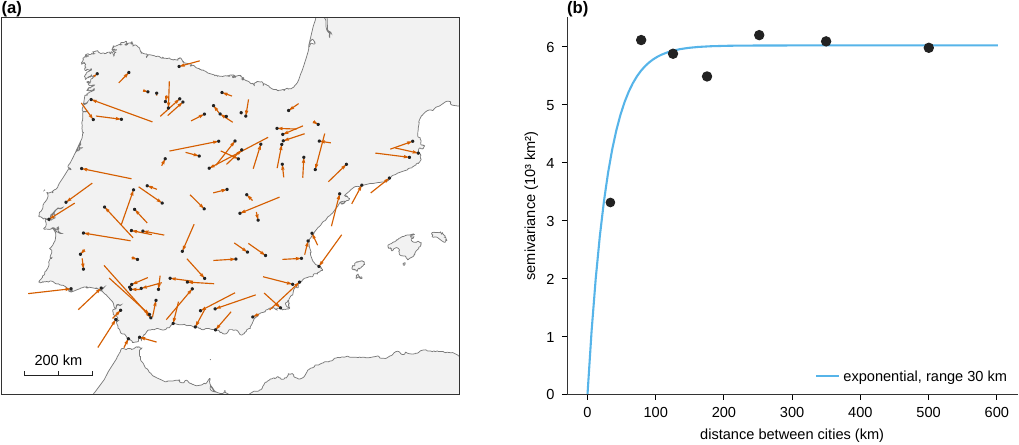}
\caption{Spatial structure of the order-1 leave-one-out residuals. (a) Residual vectors, from the predicted to the real position. (b) Empirical semivariogram of the residual vectors (marker area proportional to the number of pairs) and exponential fit. \mapnote}\label{fig:s-spatial}
\end{figure*}

\begin{figure*}[!t]
\centering
\includegraphics[width=\textwidth]{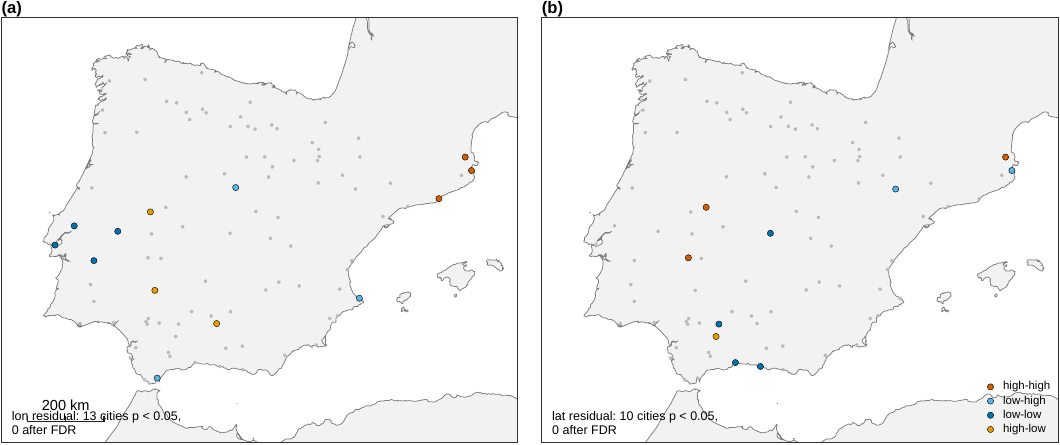}
\caption{Local Moran's $I$ of the longitude (a) and latitude (b) residuals: towns with raw $p<0.05$ by cluster type; none survives false-discovery-rate control. \mapnote}\label{fig:s-lisa}
\end{figure*}

Local Moran's $I$ with 8 nearest neighbours finds raw $p<0.05$ for a few towns in each coordinate but none after Benjamini--Hochberg control (Fig.~\ref{fig:s-lisa}). Lagrange-multiplier tests (8 nearest neighbours) for spatial error give $p=\numLmErrLonp$ (longitude) and $p=\numLmErrLatp$ (latitude). A spatial-error model fitted by maximum likelihood was discarded because its autoregressive parameter ran to the boundary of its range with these weights. The semivariogram of the residual vectors (Fig.~\ref{fig:s-spatial}) has an exponential range of about \numVgRange{} km with a negligible nugget. The GLS map with exponential covariance and simple kriging, with the semivariogram re-estimated in every leave-one-out training fold, reaches \numGlsMae{} km against \numLooMaeA{} km for OLS (paired Wilcoxon $p=\numGlsWp$) when the kriging weights are computed at the true site of the held-out town, but \numNinetyeightKrigPred{} km when they are computed at its predicted position (Table~\ref{tab:extension}).

\section{Validation schemes and order of the transformation}
\begin{table}[!htbp]
\centering
\caption{Nested comparisons of the polynomial orders: $F$ tests per equation and joint likelihood-ratio test.}
\label{tab:s-nested}
\begin{adjustbox}{max width=\linewidth}
\begin{tabular}{llrrr}
\toprule
Test & Orders & Statistic & df & $p$ \\
\midrule
F lon & 1 vs 2 & 1.75 & 3 & 0.163 \\
F lat & 1 vs 2 & 0.10 & 3 & 0.961 \\
LRT joint & 1 vs 2 & 5.58 & 6 & 0.472 \\
F lon & 2 vs 3 & 1.44 & 4 & 0.226 \\
F lat & 2 vs 3 & 4.30 & 4 & 0.003 \\
LRT joint & 2 vs 3 & 22.65 & 8 & 0.004 \\
F lon & 1 vs 3 & 1.59 & 7 & 0.149 \\
F lat & 1 vs 3 & 2.50 & 7 & 0.022 \\
LRT joint & 1 vs 3 & 28.23 & 14 & 0.013 \\
\bottomrule
\end{tabular}\end{adjustbox}
\end{table}

\begin{table*}[!t]
\centering
\caption{Mean error (km) of each order under the validation schemes; spatial blocks are $k$-means clusters of the 98 towns.}
\label{tab:s-blocks}
\begin{adjustbox}{max width=\linewidth}
\begin{tabular}{rrrrrrrr}
\toprule
Order & LOO & 10-fold & 10 blocks & 15 blocks & 20 blocks & Median (10) & P90 (10) \\
\midrule
1 & 68.1 & 68.2 & 71.5 & 69.6 & 69.9 & 66.2 & 126 \\
2 & 68.4 & 68.5 & 78.5 & 73.2 & 72.5 & 71.3 & 140 \\
3 & 65.7 & 66.2 & 86.3 & 84.2 & 80.8 & 72.0 & 172 \\
\bottomrule
\end{tabular}\end{adjustbox}
\end{table*}

\section{Coverage by covariance variant and by order}
\begin{figure*}[!t]
\centering
\includegraphics[width=\textwidth]{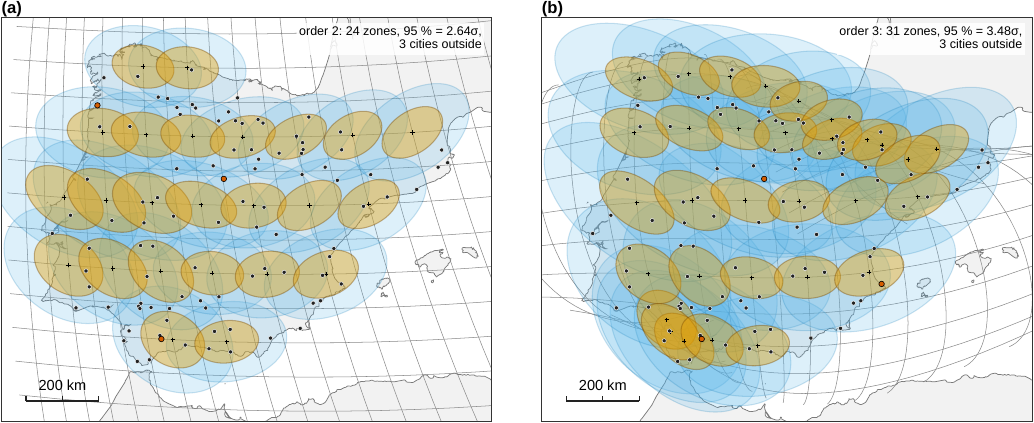}
\caption{Zones of Fig.~\ref{fig:zones} for the transformations of order 2 (a) and 3 (b). \mapnote}\label{fig:s-zonesorders}
\end{figure*}

Table~\ref{tab:s-coverage} gives the leave-one-out coverage of the 1$\sigma$ ellipse for every covariance variant and order, and the 3$\sigma$ coverage as a tail diagnostic. Global: $\Sigma=\mathbf R^\top\mathbf R/(m-p)$ of the training residuals. Global $h_0$: the same multiplied by $1+h_0$, with $h_0=\mathbf x_0^\top(\mathbf X^\top\mathbf X)^{-1}\mathbf x_0$. Province: $(n_p\Sigma_p+10\,\Sigma)/(n_p+10)$. Local (zone): the 25 training towns whose predictions are nearest to the prediction, shrunk to $\Sigma$ with the same weight. Spatial: $\Sigma$ of the training towns of each of the 10 spatial blocks, applied to the towns of the held-out block. Table~\ref{tab:s-ellipse-orders} and Fig.~\ref{fig:s-zonesorders} give the 1$\sigma$ ellipse and the 95\% region for the three orders.

\begin{table*}[!t]
\centering
\caption{Leave-one-out coverage of the $k\sigma$ ellipse per covariance variant ($k=3$: tail diagnostic only).}
\label{tab:s-coverage}
\begin{adjustbox}{max width=\linewidth}
\begin{tabular}{rlrrrrr}
\toprule
Order & $\Sigma$ & $k$ & Expected & Observed & Wilson 95\,\% & Binomial $p$ \\
\midrule
1 & global & 1 & 39.3 & 38.8 & [29.7, 48.7] & 1.000 \\
1 & global & 3 & 98.9 & 95.9 & [90.0, 98.4] & 0.024 \\
1 & global h0 & 1 & 39.3 & 39.8 & [30.7, 49.7] & 0.918 \\
1 & global h0 & 3 & 98.9 & 95.9 & [90.0, 98.4] & 0.024 \\
1 & province & 1 & 39.3 & 39.8 & [30.7, 49.7] & 0.918 \\
1 & province & 3 & 98.9 & 95.9 & [90.0, 98.4] & 0.024 \\
1 & local & 1 & 39.3 & 39.8 & [30.7, 49.7] & 0.918 \\
1 & local & 3 & 98.9 & 96.9 & [91.4, 99.0] & 0.096 \\
1 & spatial & 1 & 39.3 & 40.8 & [31.6, 50.7] & 0.758 \\
1 & spatial & 3 & 98.9 & 95.9 & [90.0, 98.4] & 0.024 \\
2 & global & 1 & 39.3 & 45.9 & [36.4, 55.8] & 0.214 \\
2 & global & 3 & 98.9 & 95.9 & [90.0, 98.4] & 0.024 \\
2 & global h0 & 1 & 39.3 & 45.9 & [36.4, 55.8] & 0.214 \\
2 & global h0 & 3 & 98.9 & 95.9 & [90.0, 98.4] & 0.024 \\
2 & province & 1 & 39.3 & 42.9 & [33.5, 52.7] & 0.471 \\
2 & province & 3 & 98.9 & 95.9 & [90.0, 98.4] & 0.024 \\
2 & local & 1 & 39.3 & 42.9 & [33.5, 52.7] & 0.471 \\
2 & local & 3 & 98.9 & 96.9 & [91.4, 99.0] & 0.096 \\
2 & spatial & 1 & 39.3 & 30.6 & [22.4, 40.3] & 0.079 \\
2 & spatial & 3 & 98.9 & 95.9 & [90.0, 98.4] & 0.024 \\
3 & global & 1 & 39.3 & 48.0 & [38.3, 57.7] & 0.098 \\
3 & global & 3 & 98.9 & 93.9 & [87.3, 97.2] & $<$0.001 \\
3 & global h0 & 1 & 39.3 & 52.0 & [42.3, 61.7] & 0.013 \\
3 & global h0 & 3 & 98.9 & 94.9 & [88.6, 97.8] & 0.005 \\
3 & province & 1 & 39.3 & 48.0 & [38.3, 57.7] & 0.098 \\
3 & province & 3 & 98.9 & 91.8 & [84.7, 95.8] & $<$0.001 \\
3 & local & 1 & 39.3 & 45.9 & [36.4, 55.8] & 0.214 \\
3 & local & 3 & 98.9 & 92.9 & [86.0, 96.5] & $<$0.001 \\
3 & spatial & 1 & 39.3 & 37.8 & [28.8, 47.6] & 0.836 \\
3 & spatial & 3 & 98.9 & 87.8 & [79.8, 92.9] & $<$0.001 \\
\bottomrule
\end{tabular}\end{adjustbox}
\end{table*}

\begin{table*}[!t]
\centering
\caption{The conformal 68\,\% and 95\,\% regions by polynomial order. $a$, $b$: semi-axes (km) of the 1$\sigma$ ellipse of the full fit with 95\,\% pairs-bootstrap intervals; Az: azimuth of the major axis (degrees from north); 1$\sigma$: leave-one-out coverage of the 1$\sigma$ ellipse (global $\Sigma$; 39.3\,\% expected under normality). Coverage: \% of held-out cities inside the conformal region (radius $q$ in $\sigma$ units, zone $\Sigma$; Wilson 95\,\% interval), expected $\geq$68\,\% and $\geq$95\,\%; LOO and spatial blocks. Zones: nodes of Ptolemy's grid inside the hull of the 98.}
\label{tab:s-ellipse-orders}
\begin{adjustbox}{max width=\linewidth}
\begin{tabular}{rrrrrrrrrrrr}
\toprule
Order & $a$ (km) & $b$ (km) & Az & 1$\sigma$ LOO & $q_{68}$ & 68\,\% LOO & 68\,\% blocks & $q_{95}$ & 95\,\% LOO & 95\,\% blocks & Zones \\
\midrule
1 & 63.2 [53.9, 71.7] & 46.9 [37.4, 53.4] & 79 & 38.8 & 1.58 & 68.4 [58.6, 76.7] & 61.2 & 2.68 & 95.9 [90.0, 98.4] & 95.9 & 22 \\
2 & 62.4 [52.2, 70.6] & 47.7 [37.0, 53.6] & 79 & 45.9 & 1.40 & 69.4 [59.7, 77.6] & 59.2 & 2.64 & 95.9 [90.0, 98.4] & 94.9 & 24 \\
3 & 61.4 [48.3, 69.1] & 45.1 [33.9, 49.6] & 88 & 48.0 & 1.38 & 68.4 [58.6, 76.7] & 57.1 & 3.48 & 94.9 [88.6, 97.8] & 94.9 & 31 \\
\bottomrule
\end{tabular}\end{adjustbox}
\end{table*}

\section{Conformal construction and calibration}
For each held-out town $i$, the map is fitted on the other 97 towns; inside them, every town $j$ is held out again to obtain 97 calibration residual vectors $\mathbf r_j$ and predicted positions. The score of $j$ is $s_j=\sqrt{\mathbf r_j^\top\Sigma_j^{-1}\mathbf r_j}$, with $\Sigma_j$ the zone covariance of the 25 calibration towns nearest to $j$ (excluding $j$), shrunk to the global calibration covariance with weight 10. The radii are the $\lceil0.68\cdot98\rceil$-th and $\lceil0.95\cdot98\rceil$-th smallest scores (68\% and 95\% regions; below, $q_i$ is the 95\% one) (the median over the held-out towns is \numQnfLocalMedian$\sigma$), and town $i$ is covered if its own score, with the zone covariance at its predicted position, does not exceed $q_i$. Variants: a single global covariance (\numQnfGlobal$\sigma$) and a circle (Euclidean distance in km, median radius \numCircleRadiusNf{} km at 95\%). The Gaussian ellipse uses $\Sigma/(m-p)$ and the $\chi^2_2$ radius \numGaussK$\sigma$. Fig.~\ref{fig:calibration} shows the coverage at levels 0.50--0.99. The radius drawn in the zone maps is the conformal quantile of the 98 leave-one-out scores, \numQnfA$\sigma$; the 95\% region is about \numAreaRatioLocal{} times the area of the Gaussian 95\% ellipse (semi-axes \numAxisANf{} $\times$ \numAxisBNf{} km against \numAxisAGauss{} $\times$ \numAxisBGauss{} km for the global ellipse). At the 90\% level, kept for comparison with earlier versions, the conformal radius is \numQninetyA$\sigma$ and the coverage \numCovNinetyA\%.

\section{Tails of the error and the empirical probability of a site}
\begin{figure}[!tbp]
\centering
\includegraphics[width=\columnwidth]{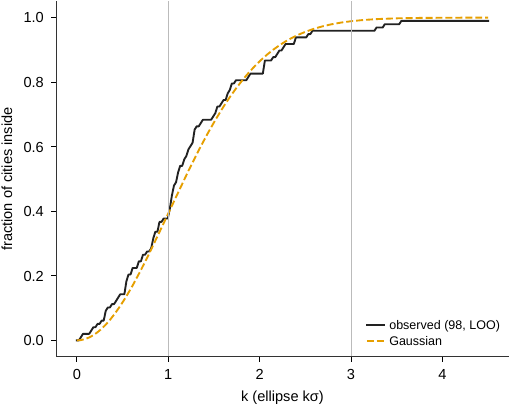}
\caption{Fraction of the 98 towns inside the $k\sigma$ ellipse (leave-one-out, global covariance) against the Gaussian curve $1-e^{-k^2/2}$; vertical lines at 1$\sigma$ and 3$\sigma$.}\label{fig:s-tails}
\end{figure}
The 3$\sigma$ ellipse contains \numCovThree\% of the towns (binomial $p=\numCovThreep$ against 98.9\%); \numNBeyondThree{} towns lie beyond it: Arunda (4.5$\sigma$), Tudae (3.5$\sigma$), Segovia (3.4$\sigma$) and Acinippo (3.3$\sigma$). Since $P=\exp(-d^2/2)$ equals the Gaussian probability of a Mahalanobis distance larger than $d$, the empirical fraction of control towns with a larger distance is a distribution-free alternative; both agree up to about 1.5$\sigma$ (0.30 against 0.32) and diverge beyond 2$\sigma$ (0.041 against 0.011 at 3$\sigma$), so for distant candidates the Gaussian $P$ is optimistic about how unusual they are.

\section{Provincial covariances}
\begin{table}[!t]
\centering
\caption{1$\sigma$ ellipse of each province (order-1 residuals). Box's $M$: $\chi^2_{6}=6.66$, $p=0.353$.}
\label{tab:s-prov}
\begin{adjustbox}{max width=\linewidth}
\begin{tabular}{lrrrr}
\toprule
Province & $n$ & $a$ (km) & $b$ (km) & Az \\
\midrule
Baetica & 22 & 60.2 & 53.5 & 117 \\
Lusitania & 15 & 69.0 & 43.5 & 94 \\
Tarraconensis & 61 & 60.8 & 40.0 & 68 \\
\bottomrule
\end{tabular}\end{adjustbox}
\end{table}

\section{The extension to 241 places}
The 143 added places are the remaining entries of \emph{Geography} II.4--6 with an identified modern location in the open catalogue \cite{Grasshoff2019} ($\Xi$ recension, $\Omega$ where $\Xi$ has no value), with the identifications of the Basel edition \cite{Stueckelberger2006} matched to Pleiades places \cite{Pleiades2016,Hotham2026}; capes and river mouths carry hand-placed coordinates of about 5 km precision. Within the order-1 fit on the 241 places, the leave-one-out error is \numExtMaeOrig{} km for the 98 towns and \numExtMaeAdded{} km for the added places: \numExtMaeCertain{} km for the \numExtNCertain{} certain matches, \numExtMaeProbable{} km for the \numExtNProbable{} probable ones and \numExtMaeUncertain{} km for the \numExtNUncertain{} uncertain ones. The order-1 semivariogram of the 241 residuals has a range of about \numExtVgRange{} km and a nugget of about half the sill, against \numNinetyeightVgRange{} km and no nugget for the 98, as expected if part of the added error is not shared with the neighbours.

\section{The identification examples}
Neither Laminium (\emph{Geography} II.6.57, Carpetani; catalogue entry 2.06.57.21 of \cite{Grasshoff2019}) nor Intercatia (II.6.50, Vaccaei; entry 2.06.50.03) is one of the 98 control towns. Table~\ref{tab:identification} and Fig.~\ref{fig:identification} use M\"uller's readings \cite{Muller1883}, the edition of the 98. For Laminium it equals the $\Xi$ recension of \cite{Grasshoff2019}, 10\textdegree50$'$ E, 39\textdegree55$'$ N; the $\Omega$ recension reads 10\textdegree20$'$ E, 39\textdegree45$'$ N, and Table~\ref{tab:s-identification} gives the distance $d'$ of each candidate under that reading. For Intercatia M\"uller, $\Xi$ and $\Omega$ agree (10\textdegree15$'$ E, 43\textdegree25$'$ N). The candidates are those discussed in \cite{Romera2025} and listed in \cite{GarciaAlonso2003} for Laminium, and those of \cite{Romera2020,GarciaAlonso2003} for Intercatia. Roman sites are located by their Pleiades places \cite{Pleiades2016}, the other candidates by the Wikidata coordinates of their town centres (accessed 9--10 December 2026).

% Generated by src/paper/identification.py from data/identification_candidates.csv.
\begin{table*}[!t]
\centering
\caption{Candidate sites of the worked examples (Table~3 of the main text): WGS84 coordinates, their source (Pleiades representative point for the Roman sites, Wikidata coordinates of the town otherwise; accessed December 2026) and the readings of each entry in M\"uller's edition and in the $\Xi$ and $\Omega$ recensions \cite{Grasshoff2019}. $d'$: Mahalanobis distance under the reading that differs from M\"uller's ($\Omega$ for Laminium; the three readings of Intercatia coincide).}
\label{tab:s-identification}
\small
\begin{adjustbox}{max width=\linewidth}
\begin{tabular}{lrrllr}
\toprule
Candidate & Lat (\textdegree) & Lon (\textdegree) & Source & URL & $d'$ ($\sigma$) \\
\midrule
\multicolumn{6}{l}{\textit{Laminium}, entry 2.06.57.21: M\"uller = $\Xi$ 10$^\circ$50$'$ E, 39$^\circ$55$'$ N; $\Omega$ 10$^\circ$20$'$ E, 39$^\circ$45$'$ N, which moves the prediction 37 km (Daimiel first, $d=0.59$)} \\
\quad Daimiel & 39.0722 & -3.6144 & Wikidata Q1631261 & \url{https://www.wikidata.org/wiki/Q1631261} & 0.59 \\
\quad Argamasilla de Alba & 39.1292 & -3.0889 & Wikidata Q1632537 & \url{https://www.wikidata.org/wiki/Q1632537} & 1.18 \\
\quad Villarrobledo & 39.2667 & -2.6000 & Wikidata Q82030 & \url{https://www.wikidata.org/wiki/Q82030} & 1.84 \\
\quad Ruidera & 38.9800 & -2.8931 & Wikidata Q1657922 & \url{https://www.wikidata.org/wiki/Q1657922} & 1.65 \\
\quad Alhambra & 38.8995 & -3.0535 & Pleiades 265946 (Laminium) & \url{https://pleiades.stoa.org/places/265946} & 1.57 \\
\quad El Bonillo & 38.9500 & -2.5331 & Wikidata Q54883 & \url{https://www.wikidata.org/wiki/Q54883} & 2.20 \\
\quad Fuenllana & 38.7561 & -2.9583 & Wikidata Q1642185 & \url{https://www.wikidata.org/wiki/Q1642185} & 1.96 \\
\quad Villanueva de los Infantes & 38.7342 & -3.0167 & Wikidata Q768433 & \url{https://www.wikidata.org/wiki/Q768433} & 1.94 \\
\multicolumn{6}{l}{\textit{Intercatia}, entry 2.06.50.03: M\"uller = $\Xi$ = $\Omega$ 10$^\circ$15$'$ E, 43$^\circ$25$'$ N} \\
\quad Ceinos de Campos & 42.0325 & -5.1492 & Wikidata Q1921049 & \url{https://www.wikidata.org/wiki/Q1921049} & -- \\
\quad Aguilar de Campos & 41.9828 & -5.1839 & Wikidata Q1776875 & \url{https://www.wikidata.org/wiki/Q1776875} & -- \\
\quad Castroverde de Campos & 41.9700 & -5.3033 & Wikidata Q1778086 & \url{https://www.wikidata.org/wiki/Q1778086} & -- \\
\quad Villanueva del Campo & 41.9863 & -5.4050 & Pleiades 236490 (Intercatia) & \url{https://pleiades.stoa.org/places/236490} & -- \\
\quad Paredes de Nava & 42.1528 & -4.6944 & Wikidata Q919652 & \url{https://www.wikidata.org/wiki/Q919652} & -- \\
\quad Medina de Rioseco & 41.8831 & -5.0428 & Wikidata Q1648251 & \url{https://www.wikidata.org/wiki/Q1648251} & -- \\
\quad Montealegre de Campos & 41.9025 & -4.8994 & Wikidata Q964867 & \url{https://www.wikidata.org/wiki/Q964867} & -- \\
\quad Villalpando & 41.8647 & -5.4131 & Wikidata Q1646362 & \url{https://www.wikidata.org/wiki/Q1646362} & -- \\
\quad Valverde de Campos & 41.8347 & -5.0369 & Wikidata Q1919588 & \url{https://www.wikidata.org/wiki/Q1919588} & -- \\
\quad La Mudarra & 41.7794 & -4.9440 & Wikidata Q1919502 & \url{https://www.wikidata.org/wiki/Q1919502} & -- \\
\bottomrule
\end{tabular}\end{adjustbox}
\end{table*}

\end{document}